\documentclass[aps,prb,twocolumn,superscriptaddress,10pt]{revtex4-2}

\usepackage{amsmath,amssymb,bm,amsthm,mathtools}
\usepackage{graphicx,float,xcolor}
\usepackage{orcidlink}
\usepackage[ruled]{algorithm2e}
\usepackage[T1]{fontenc}
\usepackage{lmodern}
\usepackage{microtype}
\usepackage{booktabs}
\usepackage{tabularx}
\usepackage{hyperref}
\usepackage[nameinlink,capitalise]{cleveref}
\usepackage{tikz}
\usepackage{pgfplots}
\usepgfplotslibrary{groupplots}
\pgfplotsset{compat=1.18}

\hypersetup{hidelinks}
\newcommand{\ii}{\mathrm{i}}
\newcommand{\e}{\mathrm{e}}
\newcommand{\E}{\mathbb{E}}
\newcommand{\one}{\bm{1}}
\newcommand{\Tr}{\operatorname{Tr}}
\newcommand{\diag}{\operatorname{diag}}

\newcommand{\dd}{\mathrm{d}}

\begin{document}
\title{Geometric Resummation, Coherent Krylov Return, and Non-Gaussian Correlations in a Gauge-Invariant Chiral-Current Ensemble}

\author{Chen-Huan Wu \orcidlink{0000-0003-1020-5977}}
\thanks{chenhuanwu1@gmail.com}
\affiliation{Department of Physics, Faculty of Science, Universiti Malaya, Kuala Lumpur 50603, Malaysia}
%\date{December 2026}

\begin{abstract}
We introduce a gauge-invariant return diagnostic for a one-dimensional random ensemble of chiral-current flavours.  Repeated flavour-space transitions form an operator-valued geometric series which, after removal of the stationary mode, gives the connected resolvent \(\mathcal R_{\rm c}=(I-P+\Pi)^{-1}-\Pi\).  For the power-law profile \(w(r)=[1+(r/b)^{2\alpha}]^{-1}\), the integrated connected return stays bounded for \(1/2<\alpha<1\), grows as \(\ln M\) at \(\alpha=1\), and grows as a power of \(M\) for \(\alpha>1\). Direct diagonalization independently shows a flow from Gaussian-unitary level statistics and extended eigenvectors toward Poisson statistics and localization. A coherent Krylov resolvent detects loop phases discarded by the intensity kernel, and the time-averaged local quantum return gives the mean inverse participation ratio. We also relate the kernel's relaxation spectrum to a Markov reference for slow-drive Fisher information.
For a weak, gauge-invariant density interaction, we derive an antisymmetrized orbital overlap tensor and show that its disjoint pair-transfer matrix elements set the initial slopes of the corresponding four-point Wick residuals. A four-mode benchmark separates phase-insensitive convolution non-Gaussianity from stabilizer purity in a fixed occupation frame. In the one-particle sector the ensemble-averaged stabilizer purity is \(6\E[I_2^2]-5\E[I_4]\). The second moment of the intensity resolvent starts to diverge at \(\alpha=3/4\), within the extended regime.
\end{abstract}
\maketitle

\section{Introduction}
Local rephasings leave hopping intensities unchanged. The quantum return can also depend on phases accumulated around closed loops. We study both quantities in a Hermitian, one-dimensional ensemble with power-law hopping. Link phases in this model are background \(U(1)\) phases. In a dynamical \(D_3\) gauge ladder, a chiral plaquette deformation can instead break a residual global symmetry and promote GOE-like level statistics~\cite{Vaia2026}. In non-Hermitian fermion chains, random imaginary gauge fields change the weights of right eigenstates and can fragment the density at finite filling~\cite{Longhi2026}. We use the chiral-current flavour construction of Ref.~\cite{Wu2023} and specify a hopping-variance profile that permits a direct calculation of repeated returns.

For the intensity walk, removing the stationary mode gives a convergent sum of kernel powers at finite size. The same geometric summation occurs in Floquet jump counting when a pair of events returns the system to its starting parity sector~\cite{YaoClerk2026}. On our ring the connected return susceptibility changes from bounded to logarithmic to algebraic growth as the hopping exponent \(\alpha\) crosses one. This threshold coincides with the known localization threshold of the power-law random-banded matrix (PRBM) ensemble~\cite{Mirlin1996,EversMirlin2008}. The local quantum return detects loop phases and gives the mean inverse participation ratio (IPR) through a long-time average. The relaxation spectrum of the intensity walk also supplies a Markov reference for slow-driving Fisher information~\cite{Karve2026}.

Projecting a nearest-neighbour density interaction onto the free orbitals gives the pair-transfer amplitudes that set the initial slopes of four-point Wick residuals. We illustrate the relation between these residuals and global purities in a four-mode model. For a one-particle state, the fixed-frame stabilizer purity reduces to participation moments and a single phase sum.

\section{Gauge-covariant chiral-current ensemble}
\label{sec:model}

We consider \(M\) current-density flavours arranged on a periodic one-dimensional flavour coordinate \(j=0,\ldots,M-1\).  The periodic distance is
\begin{equation}
 d_{ij}=\min\bigl(|i-j|,M-|i-j|\bigr).
\end{equation}
The effective single-particle current-flavour Hamiltonian is
\begin{equation}
 H_{ij}=\epsilon_i\delta_{ij}+(1-\delta_{ij})v_{ij},
 \qquad v_{ji}=v_{ij}^{*},
 \label{eq:H}
\end{equation}
where \(\epsilon_i\) are independent real Gaussian variables.  The oriented hopping can be written as \(v_{ij}=|v_{ij}|\e^{\ii A_{ij}}\), with \(A_{ji}=-A_{ij}\).  We use zero-mean complex Gaussian off-diagonal elements with
\begin{equation}
 \E |v_{ij}|^2=w(d_{ij}),
 \qquad
 w(r)=\frac{1}{1+(r/b)^{2\alpha}},
 \label{eq:variance}
\end{equation}
and set \(b=1\) unless stated otherwise.  This is the unitary version of the PRBM ensemble.  Generic loop phases break spinless time-reversal symmetry. We use Gaussian unitary ensemble (GUE) statistics as the extended-side spectral reference.
Here ``chiral current'' refers to the oriented link structure \(A_{ji}=-A_{ij}\); it should not be confused with an additional block-off-diagonal chiral symmetry of the random matrix.

Under a local change of phase,
\begin{equation}
 \begin{gathered}
 c_j\longrightarrow \e^{\ii\theta_j}c_j,\qquad
 H\longrightarrow UHU^\dagger,\\
 U=\diag(\e^{\ii\theta_0},\ldots,\e^{\ii\theta_{M-1}}),
 \end{gathered}
 \label{eq:gauge}
\end{equation}
the individual link phases change, whereas closed Wilson-loop phases and the spectrum are invariant.  The variance profile in \cref{eq:variance} is also gauge invariant.  It supplies a minimal, explicit realization of the flavour-dependent gauge-allowed couplings that were left at a more general level in Ref.~\cite{Wu2023}.

If \(H|\psi_n\rangle=E_n|\psi_n\rangle\), then \(H'U|\psi_n\rangle=E_n U|\psi_n\rangle\), so the ordered energies and their spacings are unchanged~\cite{Chowdhury2021}. Each orbital component acquires only a site phase, leaving its intensity and participation moments unchanged. Also \(|H'_{ij}|^2=|H_{ij}|^2\), so the return kernel defined below is unchanged. The spectral and return discrepancies under rephasing can be written as
\begin{equation}
 \delta_E=\frac{\max_n|E_n(H')-E_n(H)|}{\max(1,\|H\|_2)},
 \qquad
 \delta_R=\frac{|\chi_{\rm ret}'-\chi_{\rm ret}|}{\max(1,|\chi_{\rm ret}|)} .
 \label{eq:gaugeaudit}
\end{equation}
Both vanish in exact arithmetic. A related representation check arises in the gauge-fixed \(D_3\) ladder, where gauge-invariant matrix elements are preserved under the properly transformed representation~\cite{Vaia2026}; here \(U\) is a site rephasing, not a reduction to the physical sector of a dynamical gauge theory.

\section{Return kernel and geometric resummation}
\label{sec:kernel}

\subsection{Gauge-invariant transition kernel}

Define the ensemble-averaged transition weight and its normalization by
\begin{equation}
 W_{ij}=(1-\delta_{ij})w(d_{ij}),
 \qquad
 Z_M=\sum_j W_{ij}.
\end{equation}
Translation invariance makes \(Z_M\) independent of \(i\).  The row-stochastic kernel is
\begin{equation}
 P_{ij}=\frac{W_{ij}}{Z_M},
 \qquad
 \sum_jP_{ij}=1.
 \label{eq:P}
\end{equation}
Because \(W_{ij}\) is built from \(\E|H_{ij}|^2\), \(P\) is invariant under \cref{eq:gauge}.  It represents an incoherent flavour-space transition generated by a gauge-covariant microscopic hopping.  Coherent Wilson-loop information is not contained in \(P\); that limitation will be important below.

The uniform stationary projector is
\begin{equation}
 \Pi=\frac{1}{M}\one\one^{\mathsf T},
 \qquad P\Pi=\Pi P=\Pi.
 \label{eq:Pi}
\end{equation}
The stationary eigenvalue one makes \(\sum_{n\geq0}P^n\) diverge. Define the connected kernel
\begin{equation}
 \overline P=P-\Pi.
 \label{eq:Pbar}
\end{equation}
For finite \(M\ge3\), all distinct vertices are linked, so the chain is irreducible. A return is possible in both two steps (backtracking) and three steps (a triangle), which makes its period one. By Perron--Frobenius, the only eigenvalue of modulus one of \(P\) is the simple stationary eigenvalue. Subtracting \(\Pi\) replaces it by zero and leaves the other eigenvalues unchanged, so \(\rho(\overline P)<1\), where \(\rho\) denotes spectral radius.

\subsection{All-order return sum}

For a finite path-length cutoff \(K\), multiplication by \(I-x\overline P\) cancels consecutive powers:
\[
 (I-x\overline P)\sum_{n=0}^{K}x^n\overline P^{\,n}
 =I-x^{K+1}\overline P^{\,K+1}.
\]
Since \(P\) and \(\Pi\) are real symmetric, \(\|x^{K+1}\overline P^{K+1}\|_2=(|x|\rho(\overline P))^{K+1}\). Taking \(K\to\infty\) inside the convergence domain gives the operator-valued geometric series
\begin{equation}
 \mathcal R(x)=\sum_{n=0}^{\infty}x^n\overline P^{\,n}
 =\bigl(I-x\overline P\bigr)^{-1},
 \qquad |x|\rho(\overline P)<1.
 \label{eq:resolventx}
\end{equation}
The physical integrated connected return is obtained at \(x\to1^{-}\):
\begin{equation}
 \mathcal R_{\mathrm c}
 =\lim_{x\to1^-}\bigl[\mathcal R(x)-\Pi\bigr]
 =(I-P+\Pi)^{-1}-\Pi.
 \label{eq:Rc}
\end{equation}
For \(n\geq1\), \(\overline P^n=P^n-\Pi\): the identity holds at \(n=1\), and \((P^n-\Pi)(P-\Pi)=P^{n+1}-\Pi-\Pi+\Pi\) because \(P^n\Pi=\Pi P=\Pi^2=\Pi\). The \(n=0\) term becomes \(I-\Pi\) after the subtraction in \cref{eq:Rc}. Consequently
\[
 \mathcal R_{\rm c}=\sum_{n=0}^{\infty}(P^n-\Pi),\qquad
 (\mathcal R_{\rm c})_{jj}=\sum_{n=0}^{\infty}\big((P^n)_{jj}-1/M\big).
\]
On each nonstationary mode with eigenvalue \(\lambda(q)\), this sum acts as \(\sum_{n=0}^{\infty}\lambda(q)^n=(1-\lambda(q))^{-1}\); on the uniform mode it vanishes.

We define the return susceptibility
\begin{equation}
 \chi_{\mathrm{ret}}(M,\alpha)
 =\frac{1}{M-1}\Tr\mathcal R_{\mathrm c}
 =\frac{1}{M-1}\sum_{q\neq0}\frac{1}{1-\lambda(q)},
 \label{eq:chi}
\end{equation}
where \(\lambda(q)\) are the nonstationary eigenvalues of \(P\).  Equation~\eqref{eq:chi} is the central geometric-resummation result.  It contains all repeated flavour returns while requiring only the coupling profile, not the eigenvalues of \(H\).

\subsection{Analytical finite-size scaling}
\label{sec:scaling}

Because \(P\) is circulant, applying it to \(M^{-1/2}\e^{\ii q_m j}\), with \(q_m=2\pi m/M\), gives the same vector multiplied by \(\lambda(q_m)=\sum_r P_{0r}\e^{\ii q_m r}\). Pairing the \(r\) and \(-r\) terms gives a cosine, while subtracting from \(\sum_rP_{0r}=1\) gives \(1-\cos(q_mr)\). The antipodal term \(r=M/2\) is counted once when \(M\) is even. In the thermodynamic limit,
\begin{equation}
 1-\lambda(q)
 =\frac{2}{Z_\infty}\sum_{r=1}^{\infty}w(r)\,[1-\cos(qr)].
 \label{eq:dispersion}
\end{equation}
For \(\alpha>1/2\), \(Z_\infty\) is finite.  Standard long-range random-walk asymptotics~\cite{MontrollWeiss1965} give
\begin{equation}
 1-\lambda(q)\sim
 \begin{cases}
 C_{\alpha}|q|^{2\alpha-1}, & 1/2<\alpha<3/2,\\[2pt]
 C_{3/2}q^2\ln(1/|q|), & \alpha=3/2,\\[2pt]
 D_{\alpha}q^2, & \alpha>3/2,
 \end{cases}
 \label{eq:smallq}
\end{equation}
To see each case, put \(\sigma=2\alpha-1>0\), so that \(w(r)\sim b^{2\alpha}r^{-1-\sigma}\). For \(0<\sigma<2\), change variables to \(u=|q|r\) in the tail sum. The mesh is \(|q|\), and the sum divided by \(|q|^\sigma\) tends to \(b^{2\alpha}\int_0^\infty(1-\cos u)u^{-1-\sigma}\dd u\). The integrand is \(O(u^{1-\sigma})\) near zero and \(O(u^{-1-\sigma})\) at infinity, giving a finite positive constant; fixed short-distance terms are \(O(q^2)\). For \(\sigma=2\), the quadratic term of \(1-\cos(qr)\) for \(r\le 1/|q|\) instead gives \((b^3/2)q^2\sum_{r\le 1/|q|}1/r\), with the Taylor remainder and the tail both \(O(q^2)\). For \(\sigma>2\), \(r^2w(r)\) is summable, and dominated convergence gives \(D_\alpha=Z_\infty^{-1}\sum_r r^2w(r)\).

For \(0<\sigma<2\), the low-momentum part of \cref{eq:chi} is comparable in order to \(M^{\sigma-1}\sum_{m\le c M}m^{-\sigma}\) for fixed small \(c>0\); the comparison with the finite-ring symbol is detailed in \cref{sec:prbm-sre}. The sum is of order \(M^{1-\sigma}\), \(\ln M\), or a finite constant for \(\sigma<1\), \(\sigma=1\), or \(\sigma>1\), respectively. For \(\sigma<1\), the full sum converges to the integral of the inverse symbol because the small-\(q\) singularity is integrable. At \(\sigma=2\), inversion gives low-mode weights proportional in order to \(M/[m^2\ln(M/m)]\) after the overall normalization by \(M-1\). The modes \(1\le m\le M^{1/2}\) give order \(M/\ln M\); the remaining low-momentum modes give at most order \(M^{1/2}\) by summing \(m^{-2}\). For \(\sigma>2\), the same calculation uses \(M\sum_m m^{-2}\), without the logarithm. These steps yield
\begin{equation}
 \chi_{\mathrm{ret}}(M,\alpha)\sim
 \begin{cases}
 \chi_\infty(\alpha), & 1/2<\alpha<1,\\[2pt]
 A\ln M, & \alpha=1,\\[2pt]
 A_\alpha M^{2\alpha-2}, & 1<\alpha<3/2,\\[2pt]
 A_{3/2}M/\ln M, & \alpha=3/2,\\[2pt]
 B_\alpha M, & \alpha>3/2.
 \end{cases}
 \label{eq:scaling}
\end{equation}

The threshold \(\alpha=1\) has a transparent return interpretation.  For \(\alpha<1\), the integrated connected return per nonstationary mode remains finite: the long-range flavour walk is transient in the thermodynamic limit.  At \(\alpha=1\), returns become marginal and accumulate logarithmically.  For \(\alpha>1\), they diverge algebraically.  The same value separates extended and localized states in the PRBM ensemble~\cite{Mirlin1996}.  This agreement is nontrivial: the return kernel uses coupling intensities only, whereas the PRBM transition is a coherent eigenstate property.

At finite \(M\), \(\rho(\overline P)<1\) ensures convergence of \cref{eq:resolventx} at \(x=1\). In the thermodynamic limit the nonstationary mode gap closes, and the scaling in \cref{eq:scaling} is set by the summability of the low-momentum inverse gaps. At \(\alpha=1\) this sum becomes marginal and gives logarithmic growth.

\subsection{Decay of the return modes}

After \(s\) steps a nonuniform eigenmode has amplitude proportional to \(\lambda(q)^s\). Its magnitude decays as \(\e^{-s[-\ln|\lambda(q)|]}\), so the longest decay time in kernel steps is \([-\ln\max_{q\ne0}|\lambda(q)|]^{-1}\). When the slowest mode has a positive eigenvalue close to one, this time is approximately the inverse of the gap reported in \cref{tab:data}. The decay time is a property of the intensity kernel, not a spatial localization length.

Because \(P\) discards link phases, its return statistics do not distinguish GOE, GUE and GSE symmetry classes. The coherent calculation below shows directly how loop phases survive in the Hamiltonian return.

\section{Numerical verification}
\label{sec:numerics}

We diagonalize the complex Hermitian matrix in \cref{eq:H} for \(b=1\) and \(M=64,128,256,512\), retaining the central half of each spectrum from \(60\) disorder realizations per \((\alpha,M)\). The same realizations and eigenvectors are used for the stabilizer-purity diagnostics in \cref{sec:prbm-sre}. If \(E_n\) are ordered eigenvalues and \(s_n=E_{n+1}-E_n\), the adjacent-gap ratio is~\cite{OganesyanHuse2007,Atas2013}
\begin{equation}
 \widetilde r_n=\frac{\min(s_n,s_{n+1})}{\max(s_n,s_{n+1})}.
 \label{eq:r}
\end{equation}
For comparison, the GUE Wigner-surmise mean is \(0.60266\), while the large-matrix numerical estimate of Atas et al. is \(0.5996(1)\)~\cite{Atas2013}. The Poisson mean is \(2\ln2-1\simeq0.38629\). For a normalized eigenvector \(\psi_n\), we also compute
\begin{equation}
I_{2,n} \equiv \mathrm{IPR}_n=\sum_{j=0}^{M-1}|\psi_n(j)|^4.
 \label{eq:ipr}
\end{equation}
An ergodic complex vector has \(\mathrm{IPR}\propto M^{-1}\), while a localized state has a nonzero thermodynamic limit.

\begin{figure*}[t]
\centering
\includegraphics[width=\textwidth]{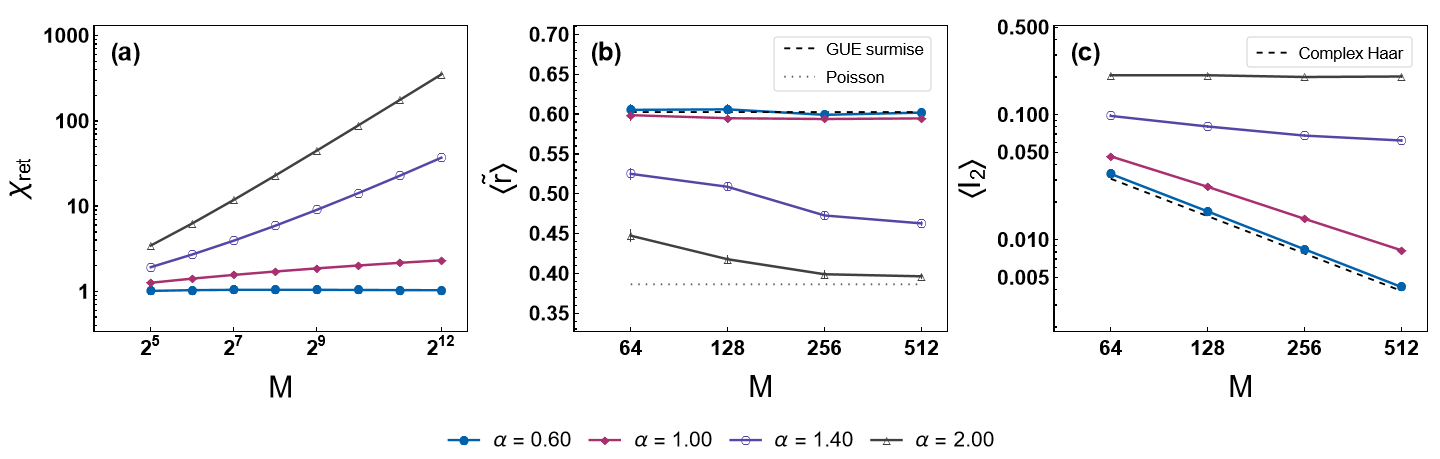}
\caption{Return and spectral diagnostics for the unitary power-law ensemble at \(b=1\). (a) The deterministic first return moment \(\chi_{\rm ret}\). (b) Mean central-window gap ratio; the GUE line is the Wigner-surmise reference \(0.60266\), and the Poisson line is \(2\ln2-1\). (c) Mean inverse participation ratio compared with the complex Haar value \(2/(M+1)\). Panels (b) and (c) use \(60\) realizations per point.}
\label{fig:results}
\end{figure*}

\Cref{tab:data} makes the contrast between the gap ratio and the IPR in \cref{fig:results} explicit. At \(\alpha=0.6\), the gap ratio is close to GUE and \(M\langle I_2\rangle\) stays near \(2.15\). At \(\alpha=1\), the gap ratio remains close to the GUE benchmark at the accessible sizes, but \(M\langle I_2\rangle\) rises from \(2.97\) at \(M=64\) to \(4.22\) at \(M=512\), moving away from the Haar value \(2M/(M+1)\). Thus near-GUE level statistics can coexist with non-Haar eigenstate scaling in the finite-size window where the deterministic return grows logarithmically. At \(\alpha=1.4\), both spectral and eigenstate diagnostics drift with size; at \(\alpha=2\), the gap ratio approaches Poisson and the IPR stays near \(0.20\).

\begin{table}[t]
\centering
\caption{Finite-size spectral and return diagnostics at \(b=1\). The kernel columns give \(\chi_{\rm ret}\) and the mixing gap \(\Delta_P=1-\max_{q\ne0}|\lambda(q)|\). Parentheses give one standard error in the last digits across the \(60\) realization means.}
\label{tab:data}
\setlength{\tabcolsep}{3pt}
\begin{tabular}{@{}cccccc@{}}
\toprule
\(\alpha\) & \(M\) & \(\chi_{\rm ret}\) & \(\Delta_P\) & \(\langle\widetilde r\rangle\) & \(\langle\mathrm{IPR}\rangle\)\\
\midrule
0.60 & 64 & 1.0366 & \(3.894\times 10^{-1}\) & 0.6054(67) & 0.03362(13) \\
    & 128 & 1.0453 & \(3.051\times 10^{-1}\) & 0.6060(53) & 0.01686(4) \\
    & 256 & 1.0470 & \(2.428\times 10^{-1}\) & 0.5992(32) & 0.00839(1) \\
    & 512 & 1.0451 & \(1.959\times 10^{-1}\) & 0.6020(21) & 0.004190(3) \\
\addlinespace
1.00 & 64 & 1.4146 & \(1.071\times 10^{-1}\) & 0.5988(71) & 0.04640(38) \\
    & 128 & 1.5647 & \(5.446\times 10^{-2}\) & 0.5949(47) & 0.02650(25) \\
    & 256 & 1.7150 & \(2.747\times 10^{-2}\) & 0.5940(33) & 0.01470(8) \\
    & 512 & 1.8657 & \(1.379\times 10^{-2}\) & 0.5947(22) & 0.00825(3) \\
\addlinespace
1.40 & 64 & 2.7143 & \(2.874\times 10^{-2}\) & 0.5251(66) & 0.09778(152) \\
    & 128 & 3.9443 & \(9.488\times 10^{-3}\) & 0.5088(41) & 0.08046(115) \\
    & 256 & 5.9000 & \(3.035\times 10^{-3}\) & 0.4728(31) & 0.06808(85) \\
    & 512 & 9.0593 & \(9.492\times 10^{-4}\) & 0.4629(24) & 0.06218(45) \\
\addlinespace
2.00 & 64 & 6.2852 & \(8.956\times 10^{-3}\) & 0.4474(72) & 0.20656(357) \\
    & 128 & 11.8529 & \(2.294\times 10^{-3}\) & 0.4178(47) & 0.20670(248) \\
    & 256 & 22.8903 & \(5.805\times 10^{-4}\) & 0.3990(38) & 0.20021(196) \\
    & 512 & 44.8643 & \(1.460\times 10^{-4}\) & 0.3964(21) & 0.20200(125) \\
\bottomrule
\end{tabular}
\end{table}

The return susceptibility probes the intensity kernel, the gap ratio probes level correlations without unfolding, and the IPR probes coherent eigenstate support. Their complementary size dependences distinguish the critical regime from its extended and localized neighbours.

\section{Return spectrum and slow-driving response}
\label{sec:qfi}

The return susceptibility fixes a zero-frequency weight in a Markov reference for a slow cyclic drive. Consider \(H(t)=H_0+(\bar v/\mu)f(\mu t)V\), with \(f(\pm\infty)=0\) and inverse duration \(\mu\). For a stationary initial state \(\rho_{-\infty}=P_0(H_0)\) with a smooth positive energy weight, \(I_{\bar v}\) is the speed Fisher information at \(\bar v=0\), normalized so that the squared fidelity is \(1-I_{\bar v}\bar v^2/4+o(\bar v^2)\). In the low-frequency linear-response regime the filter relation is~\cite{Karve2026}
\begin{equation}
 I_{\bar v}(\mu)=\frac{1}{\mu}
 \int_{-\infty}^{\infty}\frac{\dd\omega}{2\pi}\,
 \widetilde D_V(\mu\omega)|\widetilde{f'}(\omega)|^2 .
 \label{eq:speedfilter}
\end{equation}
Here \(\widetilde D_V\) is the Fourier transform of
\(\tfrac12\langle s(H_0)^2\{\delta V(t),\delta V(0)\}\rangle\), with \(s(E)=\partial_E\ln P_0(E)\). The operator \(\delta V\) excludes all zero-frequency components, including those within degenerate eigenspaces. The quantum spectrum is weighted by the corresponding matrix elements of \(V\) at nonzero energy differences, which the single-seed Hamiltonian return does not determine. A drive can modulate a site potential or a physical loop flux. A time-dependent change of gauge convention alone is not a physical drive: changing the state frame by \(U(t)\) also adds \(\ii\dot U U^\dagger\) to the transformed Hamiltonian.

For the Markov reference take the continuous-time generator \((P-I)/\tau_0\), where \(\tau_0\) is a time unit. Each nonuniform eigenmode of \(P\) decays at rate \(\gamma_q=(1-\lambda(q))/\tau_0\). A mean-zero observable has nonnegative weights \(a_q\) given by the squared Fourier coefficients in the uniform stationary inner product. The correlation \(\sum_{q\ne0}a_q\e^{-\gamma_q|t|}\) has transform
\begin{equation}
 \widetilde D_V^{(P)}(\omega)=2\sum_{q\ne0}
      \frac{a_q\gamma_q}{\gamma_q^2+\omega^2}.
 \label{eq:markovspectral}
\end{equation}
The factor two comes from the positive and negative time integrals. The connected return corresponds to uniform mode weights \(a_q=1/(M-1)\), as obtained from a centered, variance-normalized indicator of a single site. Setting \(\omega=0\) then gives
\begin{equation}
 \widetilde D_V^{(P)}(0)
 =\frac{2\tau_0}{M-1}\sum_{q\ne0}\frac{1}{1-\lambda(q)}
 =2\tau_0\chi_{\rm ret}.
 \label{eq:markov-zero}
\end{equation}
At fixed finite \(M\), \(\widetilde D_V^{(P)}(\mu\omega)\) tends to this zero-frequency value and is bounded by it. Thus for a square-integrable \(f'\),
\(\mu I_{\bar v}^{(P)}(\mu)\to 2\tau_0\chi_{\rm ret}\int |\widetilde{f'}(\omega)|^2\dd\omega/(2\pi)\).
This prefactor is a result for the Markov reference. Inferring the same \(1/\mu\) law for the quantum drive requires a regular, nonzero low-frequency quantum spectral weight. The quantum limit depends on the spectral weight of the drive matrix elements. A broadened finite-size spectrum alone gives insufficient information about the thermodynamic low-frequency limit.

\section{Coherent return in a gauge-covariant Krylov basis}
\label{sec:krylovreturn}

The return kernel of \cref{sec:kernel} treats a path as a product of intensities. A complementary resolvent treats a path as a product of complex amplitudes. We apply finite-dimensional Lanczos recursion~\cite{Bhattacharya2026} to the single-particle Hamiltonian in \cref{eq:H}.

\subsection{Spectral measures and the continued fraction}

For a normalized seed \(u\) let \(\rho_u(\dd E)=\langle u|\mathsf P_H(\dd E)|u\rangle\), where \(\mathsf P_H\) is the spectral projector measure. The amplitude and Stieltjes transform are
\begin{equation}
 \begin{aligned}
 A_u(t)&=\int \e^{-\ii Et}\rho_u(\dd E),\\
 G_u(z)&=\int\frac{\rho_u(\dd E)}{z-E}
       =\langle u|(z-H)^{-1}|u\rangle .
 \end{aligned}
 \label{eq:seed-measure}
\end{equation}
Two choices distinguish spectral and spatial information. The local seed \(u=|j\rangle\) gives weights \(|\psi_n(j)|^2\). The doubled seed \(|\Omega\rangle=M^{-1/2}\sum_j |j\rangle\otimes|j^*\rangle\), evolved by \(H\otimes I\), gives \(M^{-1}\Tr(z-H)^{-1}\) and \(M^{-1}\Tr\e^{-\ii Ht}\). In the doubled construction \((U\otimes U^*)|\Omega\rangle=|\Omega\rangle\); for a local seed, \(U|j\rangle\) differs from \(|j\rangle\) only by a phase. Both measures are therefore gauge invariant for \cref{eq:gauge}. The trace seed can equivalently be implemented on matrices with inner product \(M^{-1}\Tr(X^\dagger Y)\), starting at \(X=I\) and applying left multiplication by \(H\). The trace seed depends only on eigenvalues; it cannot distinguish unitarily conjugate matrices with different eigenvector support in the flavour basis.

Starting with \(u_0=u\), \(b_0u_{-1}=0\), the Hermitian Lanczos recurrence is
\begin{align}
 a_n&=\langle u_n|H|u_n\rangle,\qquad
 r_n=Hu_n-a_nu_n-b_nu_{n-1},\\
 b_{n+1}&=\|r_n\|,\qquad u_{n+1}=r_n/b_{n+1}.
 \label{eq:lanczos-rec}
\end{align}
It stops at an exact breakdown \(b_{n+1}=0\). To check orthogonality, \(\langle u_n,r_n\rangle=0\) by the definition of \(a_n\), and \(\langle u_{n-1},Hu_n\rangle=b_n\) by Hermiticity and the preceding step. For \(j<n-1\), the vector \(Hu_j\) belongs to \(\mathrm{span}\{u_{j-1},u_j,u_{j+1}\}\), so \(\langle u_j,Hu_n\rangle=\langle Hu_j,u_n\rangle=0\). Thus the cyclic restriction of \(H\) is a Jacobi matrix with diagonal \(a_n\) and off-diagonal \(b_{n+1}\). Write \(J_{n+1}\) for its tail on indices \(n+1,n+2,\ldots\). In the resolvent equation with source at site \(n\), the tail components satisfy \((z-J_{n+1})v_{\rm tail}=b_{n+1}|n+1\rangle v_n\). Substitution into the first row \((z-a_n)v_n-b_{n+1}\langle n+1|v_{\rm tail}\rangle=1\) gives
\begin{equation}
 g_n(z)=\bigl[z-a_n-b_{n+1}^2g_{n+1}(z)\bigr]^{-1},\qquad
 G_u(z)=g_0(z).
 \label{eq:lanczos-fraction}
\end{equation}
For a \(k\)-site truncation set \(g_{k-1}=(z-a_{k-1})^{-1}\). Repeating the Schur complement generates the continued fraction; each \(b_{n+1}^2g_{n+1}\) is an excursion self-energy, the scalar version of \cref{eq:feshbach} at that level. Equivalently \(u_n=p_n(H)u\) and \(\int p_m(E)^*p_n(E)\rho_u(\dd E)=\delta_{mn}\). In particular, with \(\mu_k=\langle u|H^k|u\rangle\),
\begin{equation}
 a_0=\mu_1,\qquad b_1^2=\mu_2-\mu_1^2,\qquad
 a_1=\frac{\mu_3-2\mu_1\mu_2+\mu_1^3}{\mu_2-\mu_1^2}.
 \label{eq:lanczos-mom}
\end{equation}
Indeed \(b_1^2=\langle(H-\mu_1)^2\rangle_u\), and \(a_1=\langle(H-\mu_1)H(H-\mu_1)\rangle_u/b_1^2\). Expanding the numerator gives \(\mu_3-2\mu_1\mu_2+\mu_1^2\langle H\rangle_u\). The recurrence determines the exact finite-size seed measure when run to closure. A finite-depth truncation limits the resolution of sharp poles and late-time revivals.

\subsection{A fixed-intensity flux test and a return--IPR identity}

Take three flavours on a ring with zero on-site energies, hopping modulus \(J>0\), and oriented loop phase \(\Phi=\arg(H_{01}H_{12}H_{20})\). The intensity kernel has \(P_{ij}=1/2\) for \(i\ne j\); the two nonstationary eigenvalues are \(-1/2\) and \(\chi_{\rm ret}=2/3\) for every \(\Phi\). The local moments, however, are
\begin{equation}
 \begin{aligned}
 \mu_1&=0,\qquad \mu_2=2J^2,\\
 \mu_3&=H_{01}H_{12}H_{20}+H_{02}H_{21}H_{10}\\
      &=2J^3\cos\Phi.
 \end{aligned}
 \label{eq:triangleflux}
\end{equation}
The two oriented closed walks are complex conjugates. Consequently \(b_1=\sqrt{2}J\) but \(a_1=J\cos\Phi\). Let \(H(\Phi_1)\) and \(H(\Phi_2)\) be two such ring Hamiltonians with the same hopping modulus \(J\) and different loop phases. They have the same intensity kernel \(P\), but their local coherent resolvents \(G_0(z;\Phi_\ell)=\langle 0|(z-H(\Phi_\ell))^{-1}|0\rangle\), for \(\ell=1,2\), use the same seed \(|0\rangle\) and differ whenever \(\cos\Phi_1\ne\cos\Phi_2\). In that case their \(z^{-4}\) coefficients in the large-\(z\) expansion are different by \cref{eq:triangleflux}. This flux test is a single-realization identity, not an assumption about flux distributions after disorder averaging.

For a nondegenerate sample, write \(p_{n,j}=|\psi_n(j)|^2\). In the square of \(A_j(t)=\sum_n p_{n,j}\e^{-\ii E_n t}\), each term is \(p_{n,j}p_{m,j}\e^{-\ii(E_n-E_m)t}\). For a nonzero difference \(\Delta=E_n-E_m\), the finite-time average of its phase is \((1-\e^{-\ii\Delta T})/(\ii\Delta T)\), whose magnitude goes to zero. At \(\Delta=0\) the time average is one. Nondegeneracy therefore leaves only \(m=n\), giving \(\sum_n p_{n,j}^2\). Summing this over \(j\) gives
\begin{equation}
 \lim_{T\to\infty}\frac{1}{TM}\int_0^T\sum_j|A_j(t)|^2\,\dd t
   =\frac{1}{M}\sum_n\mathrm{IPR}_n .
 \label{eq:time-ipr}
\end{equation}
At a degeneracy, one must first sum the weights inside each energy projector before squaring. An exact central-window variant uses \(A_j^{\mathcal W}(t)=\langle j|\mathsf P_{\mathcal W}\e^{-\ii Ht}|j\rangle\) without normalizing each seed, where \(\mathcal W\) contains the \(N_{\mathcal W}\) retained eigenvectors. Replacing \(M^{-1}\sum_j\) by \(N_{\mathcal W}^{-1}\sum_j\) in \cref{eq:time-ipr} with these amplitudes gives the mean IPR in that window. By contrast, the squared trace amplitude has time average \(1/M\) whenever the full spectrum is nondegenerate. This is why the local-seed and trace-seed calculations should be reported separately.

\section{Gaussian reference dynamics and multipoint correlations}
\label{sec:fermionic-wick}

\subsection{Disorder statistics, state Gaussianity and operator degree}

The word Gaussian has three distinct uses here: the law of random matrix entries, a level-statistics class (e.g., GUE), and a state whose ordered Majorana correlators obey Wick's rule. They are not equivalent. Each realization of \cref{eq:H} can be lifted to the quadratic, number-conserving Fock-space Hamiltonian \(\widehat H_2=\sum_{ij}H_{ij}c_i^\dagger c_j\). Its orbital Slater determinants are Gaussian on either side of the single-particle localization crossover. Starting with a Gaussian state, its quadratic evolution remains Gaussian even for a non-Gaussian law of the disorder; a mixture made by averaging the states over realizations need not be Gaussian. For this reason Wick diagnostics should be evaluated in each realization before averaging.

Let \(L\) denote the number of complex modes (\(L=M\) for the lift of \cref{eq:H}, with sites relabelled from \(1\) to \(L\)). Define \(x_j=\gamma_{2j-1}=c_j+c_j^\dagger\) and \(y_j=\gamma_{2j}=\ii(c_j^\dagger-c_j)\), with \(\{\gamma_a,\gamma_b\}=2\delta_{ab}\). For a parity-preserving state let \(\Gamma_{ab}=\tfrac{\ii}{2}\langle[\gamma_a,\gamma_b]\rangle\) and \(C_{ab}=\langle\gamma_a\gamma_b\rangle=\delta_{ab}-\ii\Gamma_{ab}\). The inverse map gives
\begin{equation}
 c_i^\dagger c_j=\tfrac14(x_ix_j+y_iy_j+\ii x_iy_j-\ii y_ix_j).
\end{equation}
For \(i=j\) this equals \((1+\ii x_i y_i)/2\). For \(i<j\), adding the Hermitian-conjugate hopping and ordering the Majoranas by mode gives
\begin{equation}
 \begin{aligned}
 &H_{ij}c_i^\dagger c_j+H_{ij}^*c_j^\dagger c_i\\
 &\quad=\tfrac{\ii}{2}\bigl[\operatorname{Re}H_{ij}(x_iy_j-y_ix_j)\\
 &\qquad\qquad+\operatorname{Im}H_{ij}(x_ix_j+y_iy_j)\bigr].
 \end{aligned}
\end{equation}
In interleaved real coordinates on \(\mathbb R^{2L}\), the Hamiltonian is
\begin{equation}
 \begin{gathered}
 \widehat H_2=\tfrac{\ii}{4}\gamma^{\mathsf T}\mathcal A\gamma
                 +\tfrac12\Tr H,\\
 J_0=\begin{pmatrix}0&1\\-1&0\end{pmatrix}.
 \end{gathered}
\end{equation}
The generator and its \(2\times2\) blocks are
\begin{equation}
 \begin{aligned}
 \mathcal A&=\operatorname{Re}H\otimes J_0
                 +\operatorname{Im}H\otimes I_2,\\
 \mathcal A^{(ij)}&=
 \begin{cases}
  \epsilon_iJ_0,&i=j,\\
  |v_{ij}|(\cos A_{ij}J_0+\sin A_{ij}I_2),&i\ne j .
 \end{cases}
 \end{aligned}
 \label{eq:micro-A}
\end{equation}
The symmetric real part, antisymmetric imaginary part and \(J_0^{\mathsf T}=-J_0\) imply \(\mathcal A^{\mathsf T}=-\mathcal A\).

The quadratic Clifford adjoint action~\cite{JozsaMiyake2008} follows directly from the CAR. Moving \(\gamma_a\) past \(\gamma_c\) and then past \(\gamma_b\) gives
\begin{align*}
 \gamma_b\gamma_c\gamma_a
 &=\gamma_b(2\delta_{ca}I-\gamma_a\gamma_c)\\
 &=2\delta_{ca}\gamma_b-(2\delta_{ba}I-\gamma_a\gamma_b)\gamma_c\\
 &=2\delta_{ca}\gamma_b-2\delta_{ba}\gamma_c+\gamma_a\gamma_b\gamma_c.
\end{align*}
Subtracting the last product gives \([\gamma_b\gamma_c,\gamma_a]=2(\delta_{ca}\gamma_b-\delta_{ba}\gamma_c)\). The scalar term \(\tfrac12\Tr H\) commutes with every Majorana, and the quadratic term is \(\tfrac{\ii}{4}\sum_{b,c}\mathcal A_{bc}\gamma_b\gamma_c\). In the Heisenberg equation (with \(\hbar=1\)), the prefactor \(\ii\cdot\ii/4=-1/4\) and the factor of \(2\) in the commutator give
\begin{align*}
 \ii[\widehat H_2,\gamma_a]
 &= -\tfrac14\sum_{b,c}\mathcal A_{bc}[\gamma_b\gamma_c,\gamma_a]\\
 &= -\tfrac12\sum_{b,c}\mathcal A_{bc}
             (\delta_{ca}\gamma_b-\delta_{ba}\gamma_c)\\
 &= -\tfrac12\left(\sum_b\mathcal A_{ba}\gamma_b
                   -\sum_c\mathcal A_{ac}\gamma_c\right).
\end{align*}
The first Kronecker delta sets \(c=a\); the second sets \(b=a\). Relabelling the dummy index \(c\) in the second sum as \(b\), and using \(\mathcal A_{ba}=-\mathcal A_{ab}\), gives
\begin{align*}
 \ii[\widehat H_2,\gamma_a]
 &= -\tfrac12\sum_b(\mathcal A_{ba}-\mathcal A_{ab})\gamma_b\\
 &= -\tfrac12\sum_b(-2\mathcal A_{ab})\gamma_b
  = \sum_b\mathcal A_{ab}\gamma_b .
\end{align*}
Thus \(\dot\gamma=\mathcal A\gamma\) and \(\gamma(t)=\e^{t\mathcal A}\gamma(0)\). In the interleaved coordinates, the real representation of a complex matrix \(Z\) is \(\mathsf R(Z)=\operatorname{Re}Z\otimes I_2-\operatorname{Im}Z\otimes J_0\). It represents complex matrix multiplication on the same vectors viewed as real, so it preserves products. Since \(\mathsf R(-\ii H)=\mathcal A\), it identifies the rotation with the real representation of the number-conserving single-particle evolution. Applying the rotation to both factors of the Majorana commutator yields
\begin{equation}
 \begin{aligned}
 \Gamma(t)&=R(t)\Gamma(0)R(t)^{\mathsf T},\\
 R(t)&=\e^{t\mathcal A}=\mathsf R(\e^{-\ii Ht})
       \in\mathsf R(U(L))\subset SO(2L).
 \end{aligned}
 \label{eq:quad-rotation}
\end{equation}
Indeed \(R(0)=I\) and \(\mathcal A\) is real antisymmetric, so \(R^{\mathsf T}R=I\) and \(\det R=1\). Under the simultaneous rephasing of \cref{eq:gauge}, \(G=\mathsf R(U)=\bigoplus_j(\cos\theta_j I_2-\sin\theta_j J_0)\) acts on the Majorana coordinates, and \(\mathcal A'=G\mathcal A G^{\mathsf T}\), \(R'=GRG^{\mathsf T}\), \(\Gamma'(t)=G\Gamma(t)G^{\mathsf T}\). The cosine and sine blocks retain the full link-phase dependence discarded by \(P\), but the two blocks mix under rephasing. In a gauge where \(H\) is real, all sine blocks vanish; a nonzero sine block in a particular gauge does not by itself establish time-reversal breaking. For the spinless site representation, the obstruction to a real gauge is a loop phase different from \(0\) or \(\pi\) modulo \(2\pi\). The result has no hopping-range restriction: \(c_i^\dagger c_j\) is always fermion-quadratic, and its Jordan--Wigner string, when written in spin variables, is part of the same operator. The linear closure survives for every \(\alpha\) in \cref{eq:variance}.

\subsection{Wick subtraction and the supercharge product}

In a Gaussian state all even moments are Pfaffians of contractions, and odd moments vanish. For four distinct ordered indices the expansion of the Pfaffian along the first row gives the directly computable residual
\begin{equation}
 \kappa_{abcd}=
 \langle\gamma_a\gamma_b\gamma_c\gamma_d\rangle
 -C_{ab}C_{cd}+C_{ac}C_{bd}-C_{ad}C_{bc}.
 \label{eq:wick-residual}
\end{equation}
The signs arise by bringing the partner of \(\gamma_a\) next to it before contracting: \(\gamma_b,\gamma_c,\gamma_d\) require zero, one, and two exchanges, giving \(+C_{ab}C_{cd}\), \(-C_{ac}C_{bd}\), and \(+C_{ad}C_{bc}\), respectively, in the Wick expectation. Subtracting this expectation reverses all three signs in the residual. More generally, for an ordered set of \(2k\) distinct indices \(I\), compare \(\langle\gamma_{i_1}\cdots\gamma_{i_{2k}}\rangle\) with Pfaffian \(\operatorname{Pf}(C_I)\), where the off-diagonal entries in the displayed index order are extended antisymmetrically. A nonzero residual at any order rules out Gaussianity. Vanishing of a selected set of four-point residuals, or even of all four-point residuals without further assumptions, does not establish Wick closure at higher orders. The use of excess cumulants in the bosonic quadrature study of Ref.~\cite{Xiang2018} motivates the subtraction, but the fermionic signs and the canonical anticommutation relations ($\{c_i, c_j^\dagger\} = \delta_{ij}, \{c_i, c_j\} = 0, \{\gamma_a, \gamma_b\} = 2\delta_{ab}$; CAR) must be retained here. A fourth cumulant of a density or current regarded as a single bilinear observable is not generally zero in a fermionic Gaussian state.

For instance put \(D_{ij}=\langle c_i^\dagger c_j\rangle\) and \(F_{ij}=\langle c_i c_j\rangle\). For \(i\ne j\), applying the three Wick pairings to \(c_i^\dagger c_i c_j^\dagger c_j\) gives the operational test
\begin{equation}
 \kappa_{ij}^{(n)}
 =\langle n_i n_j\rangle
 -\bigl(D_{ii}D_{jj}-|D_{ij}|^2+|F_{ij}|^2\bigr).
 \label{eq:n-residual}
\end{equation}
Explicitly, the direct pairing is \(\langle c_i^\dagger c_i\rangle\langle c_j^\dagger c_j\rangle=D_{ii}D_{jj}\). The pairing of the two creation operators and the two annihilation operators is \(-\langle c_i^\dagger c_j^\dagger\rangle\langle c_i c_j\rangle=-F_{ji}^*F_{ij}=+|F_{ij}|^2\), since \(F_{ji}=-F_{ij}\). The remaining pairing is \(+\langle c_i^\dagger c_j\rangle\langle c_i c_j^\dagger\rangle=D_{ij}(-D_{ji})=-|D_{ij}|^2\) for \(i\ne j\). Each term is invariant under independent mode rephasings. Individual components of \(\kappa_{abcd}\) with charged mode indices are generally only covariant. If all Majoranas in a collection are transformed by the same orthogonal rotation on their index space, the full residual tensor transforms with four factors of that rotation; its full squared norm is invariant. For a subset of components use a gauge-closed set or explicitly gauge-invariant operator products. The occupation example avoids the need to pick a Majorana frame.

The link to Ref.~\cite{Wu2023} is the supercharge product, where the allowed flavour labels and time arguments are correlated. We use the following equal-time CAR realization to evaluate the Wick subtraction:
\begin{equation}
 Q_B=\sum_{a<b}q_{ab}B_{ab},\qquad B_{ab}=\ii\gamma_a\gamma_b ,
 \label{eq:Qbtest}
\end{equation}
with real coefficients in a fixed Majorana frame and with a gauge-compatible operator choice (or link dressing) in the physical Hilbert space. Here $\{\gamma_u, \gamma_v\} = 2\delta_{uv}I$, $\gamma_u^2 = I$ and $\gamma_u\gamma_v = -\gamma_v\gamma_u$ for $u \neq v$. Write \(Q_B^2=\sum_{a<b}q_{ab}^2 B_{ab}^2+\sum_{(a,b)<(c,d)}q_{ab}q_{cd}\{B_{ab},B_{cd}\}\). The squares are \(B_{ab}^2=-\gamma_a\gamma_b\gamma_a\gamma_b=I\). For the representative overlap \((a,b),(a,c)\) with \(b\ne c\), the ordered products are \(B_{ab}B_{ac}=\gamma_b\gamma_c\) and \(B_{ac}B_{ab}=-\gamma_b\gamma_c\).
$(\gamma_b\gamma_c)^2 = \gamma_b\gamma_c\gamma_b\gamma_c = -\gamma_b^2\gamma_c^2 = -I $, $\{B_{ab}, B_{ac}\} = 0$.
Reordering indices within a pair changes both products by the same sign, so the cancellation holds for any single overlap, e.g., $\{B_{ab}, B_{ca}\} =\{B_{ba}, B_{ca}\} = 0$. For disjoint pairs interchanging the two bilinears requires four exchanges $B_{cd}B_{ab} =(-1)^4 B_{ab}B_{cd}=B_{ab}B_{cd}$, $\{B_{ab}, B_{cd}\} =-2\gamma_a\gamma_b\gamma_c\gamma_d$.
A distinct ordered product of two supercharges need not have the overlapping-pair cancellation of a square. Because the constant terms are identical for the exact and Wick evaluations, subtraction leaves only disjoint-pair residuals:
\begin{equation}
 \langle Q_B^2\rangle-\langle Q_B^2\rangle_{\rm Wick}
 =-2\sum_{\substack{(a,b)<(c,d)\\\{a,b\}\cap\{c,d\}=\varnothing}}
    q_{ab}q_{cd}\,\kappa_{abcd},
 \label{eq:supercharge-wick}
\end{equation}
Here \(<\) is any fixed total order on pairs. The covariance-matched Gaussian state \(\rho_G\) reproduces the Wick values of both \(\langle Q_B\rangle\) and \(\langle Q_B^2\rangle\). Write \(\operatorname{Var}_{\rm Wick}(Q_B)=\operatorname{Var}_{\rho_G}(Q_B)\). For a pure input, the QFI is four times the variance, so
\begin{align*}
 &F_Q[|\Psi\rangle,Q_B]-4\operatorname{Var}_{\rm Wick}(Q_B)\\
 &\qquad=4\bigl(\langle Q_B^2\rangle-\langle Q_B^2\rangle_{\rm Wick}\bigr).
\end{align*}

Let \(\rho_G=\sum_m p_m|m\rangle\langle m|\) and \(Q_{mn}=\langle m|Q_B|n\rangle\). Under unitary encoding by \(Q_B\), the initial derivative is \(\dot\rho_{mn}=\ii(p_m-p_n)Q_{mn}\). Solving the symmetric logarithmic derivative equation gives matrix elements \(2\dot\rho_{mn}/(p_m+p_n)\) on pairs with \(p_m+p_n>0\). Symmetrizing their squared moduli in the trace yields
\[
 F_Q[\rho_G,Q_B]
 =2\sum_{p_m+p_n>0}\frac{(p_m-p_n)^2}{p_m+p_n}|Q_{mn}|^2 .
\]
Write \(\bar Q=\Tr(\rho_G Q_B)\). The variance uses \(\Tr(\rho_G Q_B^2)=\sum_{m,n}p_m|Q_{mn}|^2\). Subtracting the QFI then gives
\begin{align*}
 &4\operatorname{Var}_{\rm Wick}(Q_B)-F_Q[\rho_G,Q_B]\\
 &\quad=4\sum_m p_m(Q_{mm}-\bar Q)^2\\
 &\qquad+8\sum_{\substack{m\ne n\\p_m+p_n>0}}
       \frac{p_m p_n}{p_m+p_n}|Q_{mn}|^2 \ge 0 .
\end{align*}
Equality holds exactly when \(P_{\rm supp}Q_BP_{\rm supp}=\bar QP_{\rm supp}\), where \(P_{\rm supp}\) projects onto the support of \(\rho_G\). This holds automatically for a pure reference. For a full-rank reference it requires \(Q_B=\bar QI\). If two eigenstates have the same positive population, the matrix element between them drops out of the QFI sum and can still contribute to the Wick variance.

The Wick-subtraction formula in \cref{eq:supercharge-wick} was derived using the common equal-time CAR representation in \cref{eq:Qbtest}. To apply it to the original supercharge model, one must establish an explicit map to that representation or rederive the subtraction using the original cross-sector commutation rules. Reducing the number of independent summation labels does not identify two Majorana operators. A term bilinear in one sector can still be nonquadratic on the full system if its coefficient is an operator in another sector.

To differentiate the residual in \cref{eq:wick-residual}, use \(\partial_t\langle X\rangle=\ii\langle[\widehat H,X]\rangle\) and apply the product rule to each Wick pairing. For a Gaussian initial state, the quadratic contribution to this derivative cancels because quadratic evolution preserves Wick factorization, as shown in \cref{eq:quad-rotation}. Thus a nonzero initial slope must come from the interaction. The bond calculation below evaluates it for one specific transfer channel.

\subsection{Orbital overlaps and the short-time Wick response}
\label{sec:orbital-overlap}

Weak nonlinearity couples the eigenmodes of a linear map through four-mode overlaps~\cite{ZhangLando2024}. For the fermionic model, the corresponding overlaps arise by writing a uniform nearest-neighbour density interaction in the free-orbital basis:
\begin{equation}
 \begin{gathered}
 \widehat H=\widehat H_2+g\widehat W,\qquad
 \widehat W=\sum_{j=0}^{M-1} n_j n_{j+1},\\
 d_a^\dagger=\sum_j\psi_a(j)c_j^\dagger,\qquad H\psi_a=E_a\psi_a .
 \end{gathered}
 \label{eq:local-bond-W}
\end{equation}
Here \(g\) is real and \(j+1\) is read modulo \(M\). Unlike the nonorthogonal right orbitals of the imaginary-gauge chain~\cite{Longhi2026}, the orbitals of the Hermitian \(H\) can be chosen orthonormal, giving \(\{d_a,d_b^\dagger\}=\delta_{ab}\) and the direct inverse \(c_j^\dagger=\sum_a\psi_a^*(j)d_a^\dagger\) without an overlap-matrix inverse. For distinct sites, \(n_j n_{j+1}=c_j^\dagger c_{j+1}^\dagger c_{j+1}c_j\). Substituting the inverse change of basis and combining the \(a,b\) and \(b,a\) terms gives \(c_j^\dagger c_{j+1}^\dagger=\sum_{a<b}B_{j;ab}^*d_a^\dagger d_b^\dagger\), where
\begin{equation}
 B_{j;ab}=\psi_a(j)\psi_b(j+1)-\psi_b(j)\psi_a(j+1).
 \label{eq:orbital-bond-overlap}
\end{equation}
Taking the adjoint for the annihilation pair yields
\begin{equation}
 \widehat W=\sum_{\substack{a<b\\c<d}} T_{ab,cd}\,d_a^\dagger d_b^\dagger d_d d_c,
 \qquad T_{ab,cd}=\sum_j B_{j;ab}^*B_{j;cd}.
 \label{eq:orbital-quartic-tensor}
\end{equation}
The common bond phase \(\e^{\ii(\theta_j+\theta_{j+1})}\) cancels in each product under local \(U(1)\) rephasing; changing the overall phases of the orbitals can rotate \(T_{ab,cd}\) but leaves \(|T_{ab,cd}|\) unchanged.

Let \(|S\rangle\) be a Slater determinant in the free-orbital basis, with \(c,d\) occupied and \(a,b\) empty. For \(O=d_a^\dagger d_b^\dagger d_d d_c\) let \(K_{ab;cd}=\langle O\rangle-D_{ac}D_{bd}+D_{ad}D_{bc}\), where \(D_{ac}=\langle d_a^\dagger d_c\rangle\) in this basis. All four contractions in the subtraction vanish initially, so their products have zero initial derivative. The initial slope is therefore \(\ii\langle S|[\widehat H,O]|S\rangle\). The quadratic term gives zero since \(|S\rangle\) is its eigenstate. Also \(\langle S|O=0\), while \(O|S\rangle\) is the normalized double excitation with its fermionic sign. Only the reverse transfer \(T_{cd,ab}O^\dagger\) contributes to \(\langle S|\widehat W O|S\rangle\), with \(\langle S|O^\dagger O|S\rangle=1\). Hence
\begin{equation}
 \dot K_{ab;cd}(0)=\ii g\,T_{cd,ab}.
 \label{eq:orbital-wick-response}
\end{equation}
The same channel also gives a finite-time linear response in \(g\). With \(\Delta=E_a+E_b-E_c-E_d\), the free interaction-picture operator is \(O_{\rm I}(t)=\e^{\ii\Delta t}O\). The first-order Dyson term for the expectation is \(\ii g\int_0^t\dd s\,\langle S|[\widehat W_{\rm I}(s),O_{\rm I}(t)]|S\rangle\). Only the reverse transfer contributes; its matrix element in this commutator is \(T_{cd,ab}\e^{\ii\Delta(t-s)}\). Each Wick contraction in the subtraction is zero in the unperturbed state, so their products enter only at second order. Integrating gives
\begin{equation}
 K_{ab;cd}(t)=gT_{cd,ab}\,\frac{\e^{\ii\Delta t}-1}{\Delta}
     +O\bigl((|g|t\|\widehat W\|)^2\bigr)
 \label{eq:orbital-wick-finite-time}
\end{equation}
at fixed finite size for \(|g|t\|\widehat W\|\ll1\), with the fraction interpreted as \(\ii t\) at \(\Delta=0\). The linear term is resonant in that limit; for nonzero detuning its magnitude is bounded by \(2|gT_{cd,ab}|/|\Delta|\). Thus the exact initial slope depends only on the transfer amplitude, whereas the finite-time response also depends on detuning. If \(T_{cd,ab}=0\), the first-order term vanishes; higher orders need not. The four-mode calculation below isolates a single pair-transfer channel.

Unlike the exponentially localized orbitals of the classical map~\cite{ZhangLando2024}, localized PRBM orbitals can have algebraic tails~\cite{Mirlin1996}. Suppose the four selected orbitals obey \(|\psi_k(j)|\le A_\psi[1+d(j,x_k)/\ell]^{-\alpha}\), with centers \(x_k\), core scale \(\ell>0\), and \(\alpha>1\). Let \(R\) be the largest separation of their centers. In each of the four terms of \(B_{j;ab}^*B_{j;cd}\), consider the two factors with centers separated by \(R\). Their evaluation sites are at most one step apart, so at least one of their distances to its center is at least \(\max(R-1,0)/2\). Bound that factor by its envelope at this distance and sum the other factor's envelope over the bonds. Each orbital envelope has a sum at most \(1+2\ell/(\alpha-1)\), by bounding the decreasing tail sum by an integral. There are two choices of the distant factor and four determinant terms; bounding the remaining amplitudes by \(A_\psi\) gives
\begin{equation}
 |T_{ab,cd}|\le
 8 A_\psi^4\left(1+\frac{2\ell}{\alpha-1}\right)
 \left[1+\frac{\max(R-1,0)}{2\ell}\right]^{-\alpha}.
 \label{eq:orbital-tail-bound}
\end{equation}
At fixed envelope parameters this gives an \(O(R^{-\alpha})\) bound on the overlap, and hence on the slope at fixed \(g\). It is not an equality for individual quartets, a uniform bound over all disorder realizations, or a bound uniform as \(\alpha\) approaches one.

\section{An exact interacting benchmark and global non-Gaussianity}
\label{sec:pair-benchmark}

\subsection{Gauge-covariant four-mode pair transfer}

For a minimal test in a common fermionic Fock space, choose four modes, two particles, and the quartic amplitude
\begin{equation}
 \widehat H_4=g\,c_1^\dagger c_2^\dagger c_4c_3+
               g^*c_3^\dagger c_4^\dagger c_2c_1 .
 \label{eq:quartic-pair}
\end{equation}
The lowest nonquadratic terms in a number-conserving matter Hamiltonian have degree four. Pair transfer is one such term, not the unique possibility; density interactions also occur. Number conservation is an assumption of this lift, or follows from neutrality when no charged source can supply net matter charge. Gauge covariance alone does not rule out couplings to a compensating charged field.
In \cref{eq:quartic-pair}, all four modes are distinct. Reordering \(c_4c_3=-c_3c_4\) and using the inverse Majorana map gives the complete quartic expansion in compact form:
\begin{equation}
 \widehat H_4=-\frac18\sum_{\eta\in\{0,1\}^4}
 \operatorname{Re}\!\left[g(-\ii)^{\eta_1+\eta_2}\ii^{\eta_3+\eta_4}\right]
 \prod_{j=1}^{4}\gamma_{2j-1+\eta_j}.
 \label{eq:h4-clifford}
\end{equation}
The order in the product is increasing \(j\); the prefactor follows from \(-1/16\) for the forward amplitude and the fact that a product of four distinct Majoranas is Hermitian. For instance the coefficient of \(\gamma_1\gamma_3\gamma_5\gamma_7\) is \(-\operatorname{Re}g/8\). A quartic monomial commutes with an external \(\gamma_a\); for an index at position \(s\) in the monomial its commutator with that \(\gamma_a\) is \(2(-1)^s\) times the ordered product of the other three. In particular, \([\gamma_1\gamma_3\gamma_5\gamma_7,\gamma_1]=-2\gamma_3\gamma_5\gamma_7\). Thus the Heisenberg equation has a genuine cubic component for \(g\ne0\), and the linear rotation of \cref{eq:quad-rotation} no longer closes. This is an operator statement: whether Wick residuals become nonzero is a separate, state-dependent question addressed below.
Under \(c_j'=\e^{\ii\theta_j}c_j\) the coefficient in the primed expression is \(g'=\e^{\ii(\theta_1+\theta_2-\theta_3-\theta_4)}g\). Put \(|12\rangle=c_1^\dagger c_2^\dagger|0\rangle\) and \(|34\rangle=c_3^\dagger c_4^\dagger|0\rangle\). Applying \(c_3\) to \(|34\rangle\) gives \(c_4^\dagger|0\rangle\) by the CAR, and applying \(c_4\) next gives \(|0\rangle\). The first monomial thus sends \(|34\rangle\) to \(|12\rangle\) with positive sign; its adjoint sends \(|12\rangle\) to \(|34\rangle\). In the ordered two-state basis the Hamiltonian is \(\left(\begin{smallmatrix}0&g\\g^*&0\end{smallmatrix}\right)\), with square \(|g|^2 I\). The even powers in its exponential sum to \(\cos(|g|t) I\). The odd powers sum to \(-\ii\sin(|g|t)\widehat H_4/|g|\), giving
\begin{equation}
 \begin{gathered}
 |\psi(t)\rangle=u|12\rangle+v|34\rangle,\\
 u=\cos(|g|t),\qquad v=-\ii(g^*/|g|)\sin(|g|t),\\
 p=|u|^2,\qquad x=p(1-p).
 \end{gathered}
 \label{eq:pair-wave}
\end{equation}
No one-body operator connects the two determinants. Thus \(D=\mathrm{diag}(p,p,1-p,1-p)\), \(F=0\), \(\langle n_1n_2\rangle=p\), and \(\kappa_{12}^{(n)}=x\). The pair coherence \(\langle c_1^\dagger c_2^\dagger c_4 c_3\rangle=u^*v\) has no Wick contribution and its magnitude is \(\sqrt{x}\). The state has the same covariance as the mixed Gaussian product state of independent occupations with probabilities \(p,p,1-p,1-p\); their fourth-order correlations differ. This matched reference has fluctuating total number, whereas the actual state has sharp total number. It is a Wick reference, not a mixed Gaussian state in the two-particle sector. Dephasing in the two-determinant basis also preserves \(D\) and \(\kappa_{12}^{(n)}\) but kills the pair coherence.

The imbalance \(O=(n_1+n_2-n_3-n_4)/2\) has eigenvalues \(+1,-1\) on the two configurations. The pure-state quantum Fisher information (QFI) is \(F_Q[|\Psi\rangle,O]=4(\langle O^2\rangle-\langle O\rangle^2)\). Here \(\langle O\rangle=2p-1\) and \(\langle O^2\rangle=1\), so the imbalance QFI and the return to \(|12\rangle\) are
\begin{equation}
 F_Q[|\psi(t)\rangle,O]=4[1-(2p-1)^2]=16x,\qquad
 |A_{12}(t)|^2=p.
 \label{eq:pair-qfi}
\end{equation}
The four occupations are independent in the Gaussian reference and each has variance \(x\). Thus \(\operatorname{Var}_{\rm Wick}(O)=x\), and \(F_Q[\rho_G,O]=0\) because \([O,\rho_G]=0\). In the pair state, \(\kappa_{ij}^{(n)}=+x\) for modes in the same pair and \(-x\) for modes in different pairs. With \(O=\tfrac12\sum_i s_i n_i\) and \(s=(1,1,-1,-1)\), the excess variance is
\begin{align*}
 &F_Q[|\psi(t)\rangle,O]-4\operatorname{Var}_{\rm Wick}(O)\\
 &\qquad=\sum_{i\ne j}s_i s_j\kappa_{ij}^{(n)}=12x .
\end{align*}
Each of the 12 ordered pairs contributes \(x\). For the dephased state \(\rho_{\rm deph}=p|12\rangle\langle12|+(1-p)|34\rangle\langle34|\), the excess variance remains \(12x\) and the imbalance QFI vanishes.

\subsection{Fermionic convolution purity}

The convolution-based second magic R\'enyi entropy of Ref.~\cite{Hoshino2026} is different from a stabilizer R\'enyi entropy in a fixed Pauli basis. For a pure, definite-parity input, define
\begin{align}
 U_{\rm BS}&=\exp\!\left[\frac{\pi}{4}\sum_{j=1}^L
 (c_{A,j}^\dagger c_{B,j}-c_{B,j}^\dagger c_{A,j})\right],\\
 |\Phi_{\rm BS}\rangle&=U_{\rm BS}|\psi\rangle_A|\psi\rangle_B,\notag\\
 \rho_A&=\Tr_B|\Phi_{\rm BS}\rangle\langle\Phi_{\rm BS}|,\notag\\
 \nu_2&=\Tr(\rho_A^2),\qquad \mathcal M_2=-\ln\nu_2 .
 \label{eq:mre-def}
\end{align}
The copies are fermionically ordered. For pure inputs \(\mathcal M_2=0\) precisely for Gaussian states. This criterion does not extend to mixed inputs, since a mixed Gaussian input can already give a mixed output marginal. The balanced beam splitter commutes with applying the same mode rephasing to both copies, so the output purity does not depend on their common phase convention. The bound of Ref.~\cite{Hoshino2026} for pure even-parity states is \(\mathcal M_2\le 2L\ln(4/3)-\ln(16/9)\); its even-sector Haar asymptote and SYK transition are reference results in their own settings, not predictions of a transition in our ensemble.

We calculate the two-copy marginal for the pair-transfer state and recover the known cat-state purity through a particle--hole map. At equal weights the four-copy expansion identifies the contribution of the four-point Wick residuals.

\noindent\textbf{1. Two-copy amplitude matrix.}
Let \(a_j^\dagger=c_{A,j}^\dagger\), \(b_j^\dagger=c_{B,j}^\dagger\), and abbreviate \(a_{ij}^\dagger=a_i^\dagger a_j^\dagger\) for \(i<j\), with the same convention for \(b\). The two input copies of \cref{eq:pair-wave} have configurations \(12|12\), \(34|34\), \(12|34\) and \(34|12\), with amplitudes \(u^2,v^2,uv,uv\), respectively. The beam splitter maps \(a_j^\dagger\) to \((a_j^\dagger-b_j^\dagger)/\sqrt2\) and \(b_j^\dagger\) to \((a_j^\dagger+b_j^\dagger)/\sqrt2\). By the CAR,
\[
 \frac{(a_j^\dagger-b_j^\dagger)(a_j^\dagger+b_j^\dagger)}{2}
 =\frac{a_j^\dagger b_j^\dagger-b_j^\dagger a_j^\dagger}{2}
 =a_j^\dagger b_j^\dagger.
\]
Thus the repeated configurations retain their amplitudes. In the cross terms, ordering first by mode requires four fermionic exchanges for \(34|12\) and none for \(12|34\). For an allocation \(S\subseteq[4]\) of modes to copy \(A\), the two terms have amplitudes \(uv/4\) times the respective signs \((-1)^{|\{1,2\}\setminus S|}\) and \((-1)^{|\{3,4\}\setminus S|}\). Their ratio is \((-1)^{4-|S|}\), and the sign from ordering the output by copy is common to both. All eight odd allocations cancel. The eight even allocations survive with magnitude \(|uv|/2\).

If \(A_{ST}\) is the output amplitude for \(|S\rangle_A|T\rangle_B\), then \(\rho_A=AA^\dagger\). For \(S=\{1,2\},\{3,4\}\), the signs in copy order are both positive (zero or four exchanges of the two groups), giving the block
\[
 \begin{gathered}
 B=\begin{pmatrix}u^2&uv/2\\ uv/2&v^2\end{pmatrix},\\
 \Tr(BB^\dagger)=|u|^4+|v|^4+2|uv/2|^2=1-\tfrac32 x.
 \end{gathered}
\]
The determinant is \(\det B=u^2v^2-(uv/2)^2=3u^2v^2/4\), so \(\det(BB^\dagger)=|\det B|^2=9x^2/16\).
The other six even allocations, \(\emptyset,[4],13,14,23,24\), each occupy a distinct row and column outside the block. Each therefore gives a marginal eigenvalue \(x/4\). Squaring and summing the eigenvalues uses \(\Tr[(BB^\dagger)^2]=[\Tr(BB^\dagger)]^2-2\det(BB^\dagger)\), so
\begin{equation}
 \begin{aligned}
 \nu_2&=(1-\tfrac32x)^2-2\cdot\tfrac9{16}x^2+6(x/4)^2\\
      &=1-3x+\tfrac32x^2,\qquad \mathcal M_2=-\ln\nu_2 .
 \end{aligned}
 \label{eq:pair-mre}
\end{equation}
For \(p=1/2\), \(x=1/4\). Removing the phases of \(u,v\) by left and right diagonal unitaries gives a block with diagonal \(1/2\) and off-diagonal \(1/4\), whose singular values are \(3/4\) and \(1/4\). The marginal has one eigenvalue \(9/16\) and seven eigenvalues \(1/16\). Hence \(\nu_2=[9^2+7]/16^2=88/256=11/32\). At the same weight, the density residual is \(\kappa_{12}^{(n)}=1/4\) and the imbalance QFI is \(4\).

\noindent\textbf{2. Particle--hole map to a cat state.}
The Gaussian unitary \(U_{\rm ph}=\exp[(\pi/2)\gamma_6\gamma_8]\) flips \(\gamma_6,\gamma_8\) and fixes the other Majoranas. It interchanges \(c_j\) and \(c_j^\dagger\) for \(j=3,4\), taking the two configurations to \(|1111\rangle\) and \(-|0000\rangle\) up to a common phase. A site rephasing absorbs the relative phase. Convolution purity is invariant under applying the same Gaussian unitary to both copies. For the even-\(\ell\) cat with weights \(p,1-p\), Eq.~(S90) of Ref.~\cite{Hoshino2026} gives the following purity at \(x=p(1-p)\):
\begin{equation}
 \nu_2=1-4x+2x^2+(16x-8x^2)2^{-\ell}.
 \label{eq:cat-mre-check}
\end{equation}
Setting \(\ell=4\) recovers \cref{eq:pair-mre} for any \(p\), including \(\nu_2=11/32\) at \(p=1/2\). For the balanced cat, \(\nu_2=1/8+7/2^{\ell+1}\) by Eq.~(S91) of Ref.~\cite{Hoshino2026}, so \(\mathcal M_2\) tends to \(\ln 8\). For \(K\) independent balanced pairs with zero covariance, additivity gives \(K\ln(32/11)\).

\noindent\textbf{3. Four-copy Majorana expansion.}
The four-copy construction~\cite{Hoshino2026} rewrites the two-copy marginal purity as a signed sum of products of four single-copy Majorana expectations. It therefore connects the full-state quantity \(\nu_2\) directly to the Wick residuals of \cref{eq:wick-residual}: when the covariance vanishes, the weight-four expectations are themselves Wick residuals. The four-copy operator is the parity of the normalized symmetric Majoranas \(\sum_{a=1}^4\gamma_i^{(a)}/2\). The overall parity phase in the convention of Ref.~\cite{Hoshino2026} is \(\ii^L\); with \(c_j=(\gamma_{2j-1}+\ii\gamma_{2j})/2\) it is \((-\ii)^L\). For even \(L\) both give \((-1)^{L/2}\), which equals \(+1\) for the \(2L\equiv0\pmod 8\) case used here. Expanding the ordered product assigns each Majorana index a copy label. For a colouring \(c:[2L]\to\{1,2,3,4\}\), set \(A_a=c^{-1}(a)\); regrouping by copy gives one minus sign for each inversion. Odd blocks have zero expectation in an even-parity input; the even operators factorize between copies without further signs. Thus
\begin{equation}
 \nu_2=(-\ii)^L 2^{-2L}\!
 \sum_{\substack{c\\ |A_a|\ {\rm even}\ \forall a}}
 (-1)^{\mathrm{inv}(c)}
 \prod_{a=1}^{4}\Big\langle\prod_{i\in A_a}^{\nearrow}\gamma_i\Big\rangle ,
 \label{eq:mre-colour}
\end{equation}
where \(\mathrm{inv}(c)=\#\{i<j:c(i)>c(j)\}\).

For the balanced pair, \(L=4\) and the overall phase in \cref{eq:mre-colour} is \(+1\). The two determinants differ by a double transfer, so one-body coherences vanish and each occupation equals \(1/2\). The anomalous contractions vanish by number conservation. Consequently \(\Gamma=0\), and every weight-two product with distinct indices vanishes. Weight-six expectations are proportional, up to signs, to the weight-two expectations of the complementary strings because the state has definite parity. The only surviving partitions of eight indices are therefore \((8,0,0,0)\) and \((4,4,0,0)\), up to copy order.

For \((8,0,0,0)\) there are four choices of copy, with zero inversions. Since \(\gamma_{2j-1}\gamma_{2j}=\ii(1-2n_j)\) in our convention, \(\gamma_{[8]}=\prod_j(1-2n_j)\) at \(L=4\), and its expectation is \(+1\). Empty blocks contribute unity. This sector gives \(4/256\).

For \((4,4,0,0)\), choose the two nonempty copies in \(\binom42=6\) ways. Let \(I\subset[8]\), \(|I|=4\), lie in the earlier copy and its complement \(I^{\rm c}\) in the later one. Write \(\gamma_I\) for the ordered product in \(I\). The sorting sign \(s_I=(-1)^{\mathrm{inv}(c)}\) obeys \(\gamma_I\gamma_{I^{\rm c}}=s_I\gamma_{[8]}\). Since \(\gamma_I^2=I_{\mathrm{op}}\), even parity implies \(\langle\gamma_{I^{\rm c}}\rangle=s_I\langle\gamma_I\rangle\). Thus the signed summand is \(s_I^2\langle\gamma_I\rangle^2=\langle\gamma_I\rangle^2\).

To sum these squares, multiply each \(\gamma_I\) by a phase to obtain a Hermitian string \(X_I\) with \(X_I^2=I_{\mathrm{op}}\). The product of two different strings is proportional to a nonidentity Majorana string, which is traceless, so \(\Tr(X_I X_J)=16\delta_{IJ}\). The four-mode density matrix is therefore \(\rho=16^{-1}\sum_I\langle X_I\rangle X_I\). Taking its squared trace yields \(1=\Tr(\rho^2)=16^{-1}\sum_I|\langle X_I\rangle|^2\). The phases do not change the moduli, hence \(\sum_I|\langle\gamma_I\rangle|^2=16\). The identity and parity contribute \(1\) each, and all the other weights except four vanish, leaving \(16-1-1=14\). The weight-four products are Hermitian, so this is also the sum of the ordinary squares. The sector contributes \(6\cdot14/256=21/64\). Combining both sectors gives
\[
 \nu_2=\frac{4}{256}+\frac{84}{256}=\frac{88}{256}=\frac{11}{32}.
\]
This last calculation separates the fixed parity contribution from the contribution of the full set of four-point residuals in the balanced case. When the covariance is nonzero, two-point expectations can also enter \cref{eq:mre-colour}; with more modes the sum can probe higher-order expectations.

\subsection{Fixed-frame stabilizer purity of the four-mode state}

A Gaussian state can carry fixed-frame Pauli magic and, on a specified bipartition, optimized non-local magic~\cite{Turkeshi2026,Iannotti2026}. Neither is measured by the convolution MRE. To compute the fixed-frame stabilizer R\'enyi entropy (SRE)~\cite{Leone2022,Zhang2026}, put \(X_I=\ii^{|I|(|I|-1)/2}\prod_{a\in I}^{\nearrow}\gamma_a\) and \(c_I(\rho)=\Tr(\rho X_I)\). The Jordan--Wigner mapping takes these strings bijectively to Pauli strings up to signs. The Pauli axes are fixed to the occupation frame; a general local \(U(1)\) rotation mixes \(X\) and \(Y\), so \(\mathcal Z_2\) need not be invariant unless the measurement axes are rotated as well. For \(L\) modes define
\begin{align}
 \mathcal Z_2(\rho)&=2^{-L}\sum_{I}c_I(\rho)^4,\qquad
 M_2^{\rm SRE}(\rho)=-\ln\mathcal Z_2(\rho),\label{eq:sre-base}\\
 \widetilde M_2^{\rm SRE}(\rho)&=-\ln\!\left[\frac{\mathcal Z_2(\rho)}{\Tr\rho^2}\right].
 \label{eq:sre-def}
\end{align}
The strings obey \(\Tr(X_I X_J)=2^L\delta_{IJ}\), by tensor-product orthogonality of the Pauli operators. Expanding \(\rho=2^{-L}\sum_I c_I X_I\) and taking the trace of its square gives \(2^{-L}\sum_I c_I^2=\Tr\rho^2\). For a pure state that trace is one and the two SRE definitions coincide. The mixed-state ratio normalizes by purity but still measures the chosen string frame; it does not extend the convolution's pure-state Gaussianity criterion.

In the occupation basis, the pair-transfer state \cref{eq:pair-wave} is \(u|1100\rangle+v|0011\rangle\), with \(p=|u|^2\), \(1-p=|v|^2\), \(x=p(1-p)\), and \(z=u^*v=\sqrt{x}\,\e^{\ii\varphi}\) for \(x>0\). The formula below extends to \(x=0\) independently of \(\varphi\). An occupation-basis Pauli string \(P\) flips precisely the bits where it contains \(X\) or \(Y\). To have a nonzero expectation, it must either leave each configuration unchanged (no flips) or send one into the other (four flips, since all occupations differ). Flipping one, two or three bits yields a configuration orthogonal to both. Thus of the \(4^4=256\) strings, only \(2^4=16\) diagonal strings and \(2^4=16\) full-flip strings can contribute; particular choices of \(p,\varphi\) can make some of these expectations vanish as well.

For the sixteen diagonal strings, let \(S\subseteq\{1,2,3,4\}\) mark the sites carrying \(Z\). The string \(Z_S=\prod_{j\in S}Z_j\) has sign \(d_{12}=(-1)^{|S\cap\{1,2\}|}\) on \(|1100\rangle\), since a \(Z\) on a filled site gives \(-1\). Its sign on \(|0011\rangle\) is \(d_{34}=(-1)^{|S\cap\{3,4\}|}=(-1)^{|S|}d_{12}\); the two intersection sizes add to \(|S|\). The cross terms vanish because \(Z_S\) does not flip occupations, leaving
\[
 c_{Z_S}=|u|^2 d_{12}+|v|^2d_{34}
        =d_{12}\big[p+(-1)^{|S|}(1-p)\big].
\]
There are \(\binom40+\binom42+\binom44=8\) even subsets with \(c_{Z_S}=\pm1\), and \(\binom41+\binom43=8\) odd subsets with \(c_{Z_S}=\pm(2p-1)\). Hence
\[
 \sum_S c_{Z_S}^4=8+8(2p-1)^4=8+8(1-4x)^2 .
\]

For the sixteen full-flip strings, let \(T\) carry \(Y\), with \(X\) on its complement, and let \(P_T\) be the corresponding string. All local \(X\) factors give matrix element \(1\) when flipping a bit. With \(Y|0\rangle=\ii|1\rangle\) and \(Y|1\rangle=-\ii|0\rangle\), the factors on \(T\cap\{1,2\}\) and \(T\cap\{3,4\}\) supply \(\ii\) and \(-\ii\), respectively, when the input is \(|0011\rangle\). Thus
\begin{align*}
 a_T&=\langle1100|P_T|0011\rangle
     =\ii^{|T|}(-1)^{|T\cap\{3,4\}|},\\
 c_{P_T}&=u^*v a_T+v^*u a_T^*=2\operatorname{Re}(z a_T).
\end{align*}
For even \(|T|\), \(a_T=\pm1\), so each of the eight expectations has fourth power \(16(\operatorname{Re}z)^4\). For odd \(|T|\), \(a_T=\pm\ii\), so \(\operatorname{Re}(za_T)=\mp\operatorname{Im}z\); each of the eight fourth powers is \(16(\operatorname{Im}z)^4\). It follows that
\begin{align*}
 \sum_T c_{P_T}^4
  &=128\big[(\operatorname{Re}z)^4+(\operatorname{Im}z)^4\big]\\
  &=128x^2\big[(\cos^2\varphi+\sin^2\varphi)^2
                   -2\sin^2\varphi\cos^2\varphi\big]\\
  &=128x^2\big[1-\tfrac12\sin^2(2\varphi)\big].
\end{align*}
For an independent check of the string count, the squared expectations sum to \(8+8(2p-1)^2+8(2\operatorname{Re}z)^2+8(2\operatorname{Im}z)^2=16\), consistent with \(\Tr|\psi\rangle\langle\psi|^2=1\).

Combining the two sectors and dividing by \(2^4\) in \cref{eq:sre-base} gives
\begin{align}
 \mathcal Z_2(|\psi\rangle)
 &=\frac{8+8(1-4x)^2+128x^2[1-\tfrac12\sin^2(2\varphi)]}{16}\notag\\
 &=\frac{1+(1-4x)^2}{2}
   +8x^2\left[1-\tfrac12\sin^2(2\varphi)\right].
 \label{eq:pair-sre}
\end{align}
These fourth powers retain the phase relative to the chosen \(X/Y\) axes, unlike the convolution purity. At equal weight \(p=1/2\), \(x=1/4\), the formula reduces to \(1-\frac14\sin^2(2\varphi)\). For \(\varphi=\pi/2\), \(\mathcal Z_2=1\) and \(M_2^{\rm SRE}=0\): the state is obtained from the four-qubit GHZ state by a single-qubit phase gate on its \(|1111\rangle\) component followed by \(X_1X_2\), all Clifford operations. At \(\varphi=\pi/4\), the purity is \(3/4\), so \(M_2^{\rm SRE}=\ln(4/3)\). In both cases the convolution purity is \(1-3/4+3/32=11/32\), giving \(\mathcal M_2=\ln(32/11)\). The phase of the isolated pair-transfer amplitude can be removed by local rephasing. Thus this difference in SRE compares states in a fixed frame; it does not identify an invariant loop flux.

Finally, dephasing deletes the off-diagonal entries of the two-determinant density matrix at fixed \(p\): \(z\) is replaced by zero only in the coherence terms, without changing \(x=p(1-p)\). The diagonal sector is unchanged, while every full-flip expectation vanishes. Squaring the dephased density matrix gives eigenvalues \(p^2,(1-p)^2\) and trace \(1-2x\). The ratio entering \(\widetilde M_2^{\rm SRE}\) is consequently
\[
 \frac{\mathcal Z_2(\rho_{\rm deph})}{\Tr\rho_{\rm deph}^2}
 =\frac{1+(1-4x)^2}{2(1-2x)} .
\]
It is exactly one at \(p=1/2\). Nevertheless \(\langle n_1n_2\rangle=p\), \(D_{11}=D_{22}=p\), and \(D_{12}=F_{12}=0\); hence \(\kappa_{12}^{(n)}=p-p^2=x=1/4\) as before. Erasing the pair coherence does not restore Wick factorization.

\subsection{Exact expansion about the covariance-matched Gaussian state}

For a parity-preserving state \(\rho\), let \(\rho_G\) be its Gaussian reference with the same \(\Gamma\), and write \(g_I=c_I(\rho_G)\), \(\Delta_I=c_I(\rho)-g_I\). For \(2k\) distinct indices Wick's rule gives \(g_I=\operatorname{Pf}(\Gamma_I)\): the contractions each supply a factor \(-\ii\) from \(C_{ab}=-\ii\Gamma_{ab}\) for \(a\ne b\), and the string phase cancels their product since \(\ii^{k(2k-1)}(-\ii)^k=1\). Odd strings vanish by parity, and \(\Delta_I\) is zero at weights zero and two by matching the trace and covariance. At weight four, \(X_{\{a,b,c,d\}}=-\gamma_a\gamma_b\gamma_c\gamma_d\), so \(\Delta_I=-\kappa_{abcd}\). In the product of four factors \(g_I+\Delta_I\), the term with \(j\) residual factors occurs \(\binom 4j\) times, according to the slots occupied by \(\Delta_I\). The \(j=0\) term is precisely the Gaussian reference and cancels in the subtraction. Summing the other four terms gives
\begin{equation}
 \mathcal Z_2(\rho)-\mathcal Z_2(\rho_G)
 =2^{-L}\sum_I(4g_I^3\Delta_I+6g_I^2\Delta_I^2+4g_I\Delta_I^3+\Delta_I^4).
 \label{eq:sre-binomial}
\end{equation}
The normalization for the mixed-state ratio also changes, because
\(\Tr\rho^2-\Tr\rho_G^2=2^{-L}\sum_I(2g_I\Delta_I+\Delta_I^2)\).
For a Gaussian input, choose the matched reference \(\rho_G(t)\) at each time. Initially \(\Delta_I(0)=0\). Every derivative of a term with \(\Delta_I^j\), \(j\ge2\), therefore vanishes at the initial time, as does the part of the linear-term derivative proportional to \(\dot g_I\Delta_I\). The surviving term is \(4g_I(0)^3\dot\Delta_I(0)\). Separate the four-point contribution from higher weights and set \(g_I=g_I(0)\) in the following expression:
\begin{equation}
 \begin{aligned}
 &\left.\frac{\dd}{\dd t}
       [\mathcal Z_2(\rho)-\mathcal Z_2(\rho_G)]\right|_{0}\\
 &\qquad=2^{2-L}\biggl[-\sum_{|I|=4}g_I^3\dot\kappa_I(0)\\
 &\hspace{5.5em}+\sum_{\substack{|I|\ge 6\\|I|\ {\rm even}}}
                  g_I^3\dot\Delta_I(0)\biggr].
 \end{aligned}
 \label{eq:sre-slope}
\end{equation}
For the raw \(\mathcal Z_2(\rho(t))\), differentiating the definition instead gives \(4\cdot2^{-L}\sum_I c_I(0)^3\dot c_I(0)\), which contains the change of the Gaussian reference as well. Using \(\dot c_I(0)=\ii\langle[H,X_I]\rangle_0\), this is \(4\ii\,\langle[H,W_G]\rangle_0\), where \(W_G=2^{-L}\sum_I g_I(0)^3X_I\) for a Gaussian input. For a Fock product only diagonal strings have nonzero \(g_I(0)\), so the input is an eigenstate of \(W_G\). Both terms in the commutator then give the same eigenvalue times \(\langle H\rangle_0\), and the slope vanishes. In the pair benchmark \(x=\tfrac14\sin^2(2|g|t)=|g|^2t^2+O(t^4)\). The expansion of \cref{eq:pair-sre} begins with \(\mathcal Z_2=1-4x+O(x^2)\); the convolution purity in \cref{eq:pair-mre} begins with \(1-3x+O(x^2)\), so \(\mathcal M_2=3|g|^2t^2+O(t^4)\). The pair coherence in \cref{eq:pair-wave} is already linear in \(t\). Extension of a Slater input alone does not guarantee a nonzero slope: \cref{eq:quartic-pair} annihilates every one-particle input. More generally the pure-state convolution MRE has zero first derivative at a pure Gaussian input, since it is differentiable and has a minimum there.

\section{Exact one-particle SRE and participation-moment scaling}
\label{sec:prbm-sre}

\subsection{Summing the fourth powers without enumerating Pauli strings}

Fix a normalized PRBM eigenvector \(n\). In the occupation frame with \(L=M\), write
\[
 \begin{gathered}
 |\Psi\rangle=\sum_{k=0}^{M-1}\psi_n(k)|k\rangle,\qquad
 \psi_n(k)=\sqrt{p_k}\e^{\ii\theta_k},\\
 |k\rangle=c_k^\dagger|0\rangle=|0\cdots1_k\cdots0\rangle .
 \end{gathered}
\]
We suppress \(n\) in the weights and phases. Then \(I_q=\sum_k p_k^q\), \(I_2=\mathrm{IPR}_n\) as in \cref{eq:ipr}, and \(I_4=I_{4,n}\). Write \(\mathcal Z_2=\mathcal Z_{2,\mathrm{diag}}+\mathcal Z_{2,\mathrm{off}}\) according to whether the Pauli string contains any \(X/Y\) factors.

A diagonal Pauli string assigns a sign \(\varepsilon_j=+1\) for \(I_j\) and \(-1\) for \(Z_j\). Its expectation in \(|\Psi\rangle\) is \(\sum_j \varepsilon_j p_j\). Averaging its fourth power over all sign choices, only terms in which every index occurs an even number of times survive. These include the \(p_j^4\) terms and six permutations of each \(p_i^2p_j^2\) with \(i<j\). Thus
\begin{equation}
 \begin{aligned}
 \mathcal Z_{2,\mathrm{diag}}
 &=2^{-M}\sum_{\{\varepsilon\}}
       \left(\sum_j\varepsilon_jp_j\right)^4\\
 &=I_4+6\sum_{i<j}p_i^2p_j^2
   =3I_2^2-2I_4 .
 \end{aligned}
 \label{eq:one-sre-diag}
\end{equation}

For the off-diagonal sector, let \(F\) be the set of sites carrying \(X\) or \(Y\), and set \(f=|F|\). Acting on \(|k\rangle\), the new occupation set is \(F\mathbin{\triangle}\{k\}\), the symmetric difference of \(F\) and \(\{k\}\); \(Y\) changes the phase but flips the same occupation as \(X\). The particle number of the result is \(1+f-2\mathbf 1_{\{k\in F\}}\). If \(f\) is odd, this number is even. If \(f\ge4\), it is at least three. Therefore an off-diagonal string can contribute only for \(F=\{i,j\}\) and \(k=i\) or \(j\), in which case it exchanges those two one-particle basis states. For \(k\notin\{i,j\}\) the output instead has three particles. In the two contributing matrix elements all \(M-2\) spectator sites are empty. Each \(I\) or \(Z\) on those sites contributes \(+1\), so each two-site result has a multiplicity \(2^{M-2}\).

For two flips at \(i<j\), set \(z_{ij}=\psi_n(i)^*\psi_n(j)\). For \(P_{ij}=\sigma_i\otimes\sigma_j\) the expectation is
\[
 c_{P_{ij}}=2\operatorname{Re}\bigl(z_{ij}
                  \langle10|P_{ij}|01\rangle\bigr),
\]
with occupations ordered as \(i,j\). The four matrix elements and expectations are
\[
\begin{array}{c|c|r}
 P_{ij}&\langle10|P_{ij}|01\rangle&c_{P_{ij}}\\ \hline
 X_iX_j &1&2\operatorname{Re}z_{ij}\\
 Y_iY_j &1&2\operatorname{Re}z_{ij}\\
 X_iY_j &-\ii&2\operatorname{Im}z_{ij}\\
 Y_iX_j &\ii&-2\operatorname{Im}z_{ij}
\end{array}
\]
Writing \(z_{ij}=|z_{ij}|\e^{\ii\phi_{ij}}\), we obtain
\begin{align*}
 \sum_{\sigma_i,\sigma_j\in\{X,Y\}}c_{P_{ij}}^4
 &=32\bigl[(\operatorname{Re}z_{ij})^4
       +(\operatorname{Im}z_{ij})^4\bigr]\\
 &=32|z_{ij}|^4\bigl[1-\tfrac12\sin^2(2\phi_{ij})\bigr].
\end{align*}
Here \(|z_{ij}|^4=p_i^2p_j^2\) and \(\phi_{ij}=\theta_j-\theta_i\). Including the normalization in \cref{eq:sre-base} and the spectator multiplicity gives
\begin{align}
 \mathcal Z_{2,\mathrm{off}}
 &=2^{-M}2^{M-2}\sum_{i<j}
     32p_i^2p_j^2\big[1-\tfrac12\sin^2(2\phi_{ij})\big]\notag\\
 &=8\sum_{i<j}p_i^2p_j^2-4\sum_{i<j}p_i^2p_j^2\sin^2(2\phi_{ij})\notag\\
 &=4(I_2^2-I_4)-2\sum_{i\ne j}p_i^2p_j^2\sin^2(2\phi_{ij}).
 \label{eq:one-sre-off}
\end{align}
The last line uses symmetry under \(i\leftrightarrow j\) and \(\sum_{i\ne j}p_i^2p_j^2=I_2^2-I_4\). To compute this contribution in one pass, set \(S_4^\phi=\sum_j p_j^2\e^{4\ii\theta_j}\). Expanding the modulus square gives
\[
 |S_4^\phi|^2=I_4+
   2\sum_{i<j}p_i^2p_j^2\cos(4\phi_{ij}).
\]
Since \(8[1-\tfrac12\sin^2(2\phi)]=6+2\cos(4\phi)\), the off-diagonal contribution is also \(3(I_2^2-I_4)+|S_4^\phi|^2-I_4\). Adding \cref{eq:one-sre-diag} yields
\begin{align}
 \mathcal Z_2(\Psi)&=6I_2^2-6I_4+|S_4^\phi|^2 \notag\\
 &=7I_2^2-6I_4-2\sum_{i\ne j}p_i^2p_j^2\sin^2[2(\theta_j-\theta_i)].
 \label{eq:one-sre-exact}
\end{align}
The first line is linear in \(M\) to evaluate. This is an SRE of a Gaussian state: its MRE is zero. The phases of its components depend on the frame, unlike closed-loop fluxes.

For the independent circular complex hoppings in \cref{eq:H}, multiplication of \(H_{ij}\) by \(\e^{\ii(\omega_i-\omega_j)}\) leaves the law of each independent off-diagonal variable unchanged and conjugates the opposite-triangle entry accordingly. An energy-selected nondegenerate eigenprojector transforms by conjugation while all \(p_j\) are unchanged. Under this rephasing, the cross terms of \(|S_4^\phi|^2\) acquire factors \(\e^{4\ii(\omega_j-\omega_i)}\). The average of each such factor over independent uniform angles is the product of two integrals \(\int_0^{2\pi}\e^{\pm4\ii\omega}\dd\omega/(2\pi)=0\) for \(i\ne j\), whereas the \(i=j\) terms are unchanged. Averaging over the phase orbit is therefore exact for this ensemble and requires no assumption on the distribution of intensities. Inserting \(\mathbb E_\theta[|S_4^\phi|^2\mid p]=I_4\) into \cref{eq:one-sre-exact} gives
\begin{equation}
 \mathbb E_\theta[\mathcal Z_2\mid p]=6I_2^2-5I_4,\qquad
 \mathbb E[\mathcal Z_2]=6\mathbb E[I_2^2]-5\mathbb E[I_4].
 \label{eq:sre-phase-average}
\end{equation}
This is an average of the purity, not an average of the entropy or the purity of a dephased state. As a distinct reference, a Haar complex vector has Dirichlet\((1,\ldots,1)\) intensities: its components are normalized independent complex Gaussians, whose squared moduli before normalization are independent exponentials. The simplex moment formula
\[
 \mathbb E_{\rm Haar}\prod_j p_j^{k_j}
 =\frac{(M-1)!\prod_j k_j!}{(M-1+\sum_j k_j)!}
\]
follows by taking the ratio of the Dirichlet integrals with and without \(\prod_j p_j^{k_j}\). Let \(D_M=M(M+1)(M+2)(M+3)\). In \(I_4\) there are \(M\) terms with numerator \(4!=24\); in \(I_2^2=I_4+\sum_{i\ne j}p_i^2p_j^2\) there are additionally \(M(M-1)\) terms with numerator \(2!2!=4\). Thus
\begin{align*}
 6\E_{\rm Haar} I_2^2-5\E_{\rm Haar} I_4
 &=\frac{6[24M+4M(M-1)]-5(24M)}{D_M}\\[-2pt]
 &=\frac{24M^2}{D_M}.
\end{align*}
Taking minus the logarithm gives two leading powers of \(\ln M\) and the correction \(\sum_{j=1}^3\ln(1+j/M)=6/M+O(M^{-2})\), so that the annealed entropy is
\begin{equation}
 \begin{aligned}
 -\ln\E_{\rm Haar}\mathcal Z_2
 &=-\ln\!\left[\frac{24M}{(M+1)(M+2)(M+3)}\right]\\
 &=2\ln M-\ln24+\frac6M+O(M^{-2}).
 \end{aligned}
 \label{eq:sre-haar}
\end{equation}
Unitary level repulsion alone does not fix the Haar prefactor for PRBM intensities.

\subsection{Return-moment scaling and numerical tests}

\begin{figure*}[t]
\centering
\includegraphics[width=\textwidth]{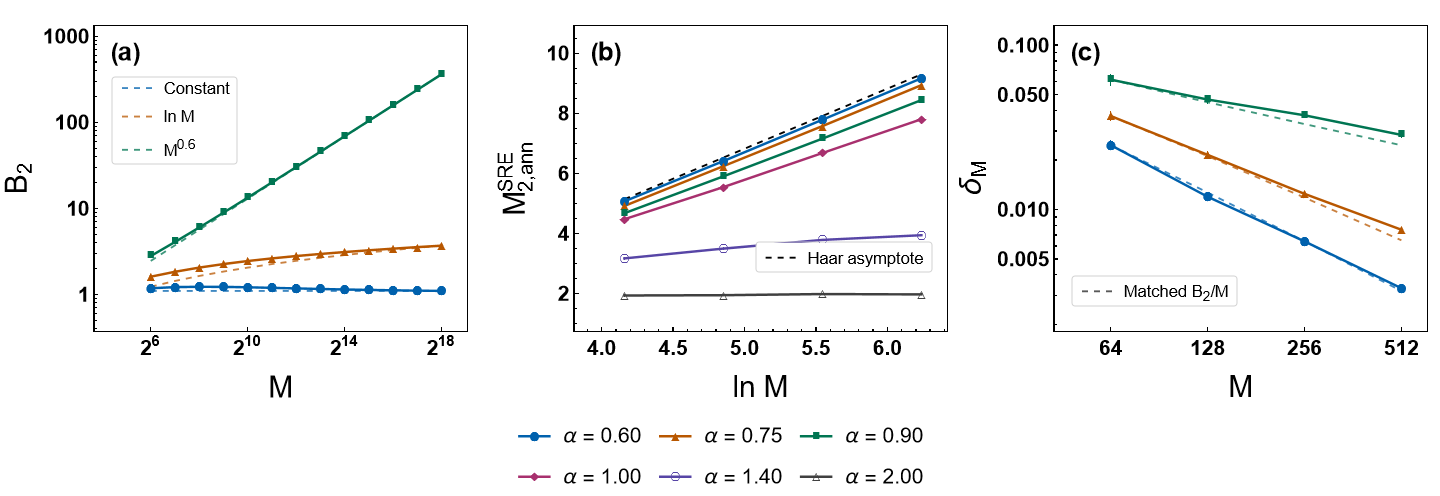}
\caption{(a) Deterministic \(B_2\) from the FFT on rings with \(M=2^6,\ldots,2^{18}\). The guides are a constant, \(\ln M\), and \(M^{0.6}\), normalized at the largest \(M\) for \(\alpha=0.60,0.75,0.90\), respectively. (b) Annealed SRE from the direct fixed-frame purity with the Haar asymptote \(2\ln M-\ln24\). (c) Relative IPR variance \(\delta_M\). The dashed curves in (c) are \(B_2/M\), rescaled to agree with \(\delta_M\) at \(M=64\). Error bars in (b) and (c) indicate one standard error from the realization jackknife.}
\label{fig:sre-data}
\end{figure*}

\begin{table*}[t]
\centering
\caption{Participation statistics and annealed SRE at \(M=512\), with \(b=1\). The phase-orbit column uses the purity in \cref{eq:sre-phase-average} before taking the logarithm. The effective slope is the change in the direct annealed SRE between \(M=64\) and \(512\), divided by \(\ln 8\); it is not a fitted asymptotic exponent. Parentheses indicate one standard error in the last displayed digits. Uncertainties of the moments and entropies use the realization jackknife; the slope uncertainty shown at \(\alpha=1\) propagates the two endpoint errors.}
\label{tab:sre-data}
\setlength{\tabcolsep}{10pt}
\begin{tabular}{@{}ccccccc@{}}
\toprule
\(\alpha\) & \(c_M\) & \(\delta_M\) & \(\eta_M\) & \shortstack{Annealed\\SRE} & \shortstack{Phase-orbit\\SRE} & \shortstack{Effective\\slope}\\
\midrule
0.60 & 2.145 & 0.00332(5) & 0.0148 & 9.167(1) & 9.167 & 1.971 \\
0.75 & 2.407 & 0.0075(1) & 0.0217 & 8.939(2) & 8.939 & 1.935 \\
0.90 & 3.084 & 0.0284(8) & 0.0465 & 8.443(5) & 8.443 & 1.812 \\
1.00 & 4.222 & 0.0907(79) & 0.1092 & 7.805(7) & 7.805 & 1.601(8) \\
1.40 & 31.834 & 0.3635(79) & 0.6319 & 3.942(12) & 3.942 & 0.371 \\
2.00 & 103.424 & 0.2666(37) & 0.8371 & 1.971(9) & 1.971 & 0.018 \\
\bottomrule
\end{tabular}
\end{table*}

In the extended regime of the weak-coupling orthogonal PRBM model, the relative IPR variance contains the mode sum \(M^{-2}\sum_{q\ne0}\Pi(q)^2\), with \(\Pi(q)\propto |q|^{-\sigma}\) (see Eq.~(42) of Ref.~\cite{Mirlin1996}). For the intensity kernel, we use the same exponent \(\sigma=2\alpha-1\) as in \cref{sec:scaling} and define the second moment of the connected resolvent directly:
\begin{equation}
 B_2=\frac{1}{M-1}\Tr\mathcal R_{\rm c}^2
     =\frac{1}{M-1}\sum_{q\ne0}(1-\lambda(q))^{-2}.
 \label{eq:kernel-b2}
\end{equation}
The finite-ring symbol obeys \(1-\lambda(q)\asymp |q|^\sigma\) for \(0<\sigma<2\) uniformly between the smallest nonzero momentum and a fixed small cutoff. For an upper bound, split the sum over link lengths at \(r=1/|q|\) and use \(1-\cos(qr)\le\min(2,q^2r^2/2)\). Extending the long-distance bound to infinity gives an upper bound of order
\[
 |q|^2\sum_{r\le1/|q|}r^{1-\sigma}
       +\sum_{r>1/|q|}r^{-1-\sigma}
 \asymp |q|^\sigma .
\]
For a lower bound restrict to \(1/|q|\le r\le2/|q|\); since \(|q|\ge2\pi/M\), this interval fits within \(M/2\). On it \(1-\cos(qr)\) is bounded below by a positive constant, there are order \(1/|q|\) terms, and each weight is of order \(|q|^{1+\sigma}\). The row normalization stays finite and bounded away from zero. For \(\sigma=2\), using all \(r\le1/|q|\) instead gives matching bounds proportional to \(q^2\ln(1/|q|)\); for \(\sigma>2\) a single nearest-neighbour term gives the lower bound \(q^2\), matching the summable second-moment upper bound.

In the extended interval, insert \(q_m=2\pi m/M\) into \cref{eq:kernel-b2}, so the small-\(q\) part of \(B_2/M\) is of order \(M^{2\sigma-2}\sum_{m\le cM}m^{-2\sigma}\), including the identical order of negative momenta. For the rest of the spectrum, the nearest-neighbour term bounds \(1-\lambda(q)\) away from zero and contributes only \(O(M^{-1})\) to \(B_2/M\). By integral comparison the partial sum is of order \(M^{1-2\sigma}\) if \(2\sigma<1\), grows as \(\ln M\) if \(2\sigma=1\), and tends to a finite positive limit if \(2\sigma>1\). Multiplying by \(M^{2\sigma-2}\) and using \(2\sigma-2=4\alpha-4\) gives
\begin{equation}
 \frac{B_2}{M}\asymp
 \begin{cases}
 M^{-1},&1/2<\alpha<3/4,\\
 (\ln M)/M,&\alpha=3/4,\\
 M^{4\alpha-4},&3/4<\alpha<1.
 \end{cases}
 \label{eq:b2-regimes}
\end{equation}
\Cref{fig:sre-data}(a) plots \(B_2\) to show the crossover from saturation to logarithmic and power-law growth. The guide at \(\alpha=0.90\) grows as \(M^{0.6}\). At \(\alpha=3/4\), the infrared integral of \(|q|^{-2\sigma}\) becomes logarithmically divergent. This marks the onset of divergence in \(B_2\) within the extended regime. The normalized moment \(B_2/M\) still tends to zero throughout \(1/2<\alpha<1\).

To isolate the variance contribution, set \(c_M=M\,\mathbb E I_2\), \(\delta_M=\operatorname{Var}(I_2)/(\mathbb E I_2)^2\) and \(\eta_M=\mathbb E I_4/(\mathbb E I_2)^2\). Since \(\mathbb E[I_2^2]=(\mathbb E I_2)^2(1+\delta_M)\), factoring \(6(\mathbb E I_2)^2=6c_M^2/M^2\) out of \cref{eq:sre-phase-average} leaves \(1+\delta_M-\tfrac56\eta_M\). Taking minus the logarithm and then expanding its last term gives
\begin{align}
 M_{2,\mathrm{ann}}^{\rm SRE}
 &=2\ln M-\ln(6c_M^2)\notag\\
 &\quad-\ln(1+\delta_M-\tfrac56\eta_M)\\
 &=2\ln M-\ln(6c_M^2)-\delta_M+\tfrac56\eta_M\notag\\
 &\quad+O((|\delta_M|+\eta_M)^2).
 \label{eq:sre-ann-scaling}
\end{align}
The expansion assumes a small correction. The prefactor \(c_M\) may itself have finite-size corrections and the \(I_4\) term may compete with the variance term. The quenched entropy is \(-\mathbb E\ln\mathcal Z_2\). Its difference from the annealed entropy is \(-\mathbb E\ln(1+\varepsilon)\) with \(\varepsilon=\mathcal Z_2/\mathbb E\mathcal Z_2-1\), which is nonnegative by convexity of \(-\ln\). If \(|\varepsilon|\le a<1\) uniformly, expand \(-\ln(1+\varepsilon)=-\varepsilon+\varepsilon^2/2+O(|\varepsilon|^3)\); the first term averages to zero. Without control of the tails of the logarithm it is not legitimate to infer the gap from \(\delta_M\).

At criticality the observable measures the second moment of the IPR, not the fourth participation moment alone. Since \(I_2^2-I_4=2\sum_{i<j}p_i^2p_j^2\ge0\), the diagonal contribution \(3I_2^2-2I_4\) is at least \(I_2^2\). The off-diagonal sum is nonnegative, and the triangle inequality gives \(|S_4^\phi|\le\sum_jp_j^2=I_2\). The total in \cref{eq:one-sre-exact} is thus bounded by \(I_2^2\le\mathcal Z_2\le7I_2^2\), even without phase averaging. If \(\mathbb E[I_2^2]\asymp M^{-\tau_{22}}\), taking expectations and then minus logarithms bounds the annealed SRE between \(-\ln\mathbb E[I_2^2]-\ln7\) and \(-\ln\mathbb E[I_2^2]\). Both have leading slope \(\tau_{22}\) in \(\ln M\).

The upper bound \(I_2^2\le I_3\) follows from Cauchy--Schwarz on \(\sum_j p_j^{1/2}p_j^{3/2}\) and \(\sum_jp_j=1\). Consequently \(\mathbb E I_4\le\mathbb E[I_2^2]\le\mathbb E I_3\), while Jensen also gives \((\mathbb E I_2)^2\le\mathbb E[I_2^2]\). If \(\mathbb E[I_q]\asymp M^{-\tau(q)}\), comparing decay powers gives \(\tau(3)\le\tau_{22}\le\min[\tau(4),2\tau(2)]\), with the inequalities reversed from those on the moments because \(M^{-\tau}\) decreases with \(\tau\). On the localized side, \(\liminf_M\mathbb E I_2>0\) implies \(\liminf_M\mathbb E\mathcal Z_2\ge(\liminf_M\mathbb E I_2)^2>0\), hence a size-independent bound on the annealed SRE.

For each retained eigenvector we evaluate the phase-sensitive expression in \cref{eq:one-sre-exact} in the site occupation frame, average \(\mathcal Z_2\) over the central window and the disorder, and take the negative logarithm last. We also evaluate the phase-orbit expression in \cref{eq:sre-phase-average} on the same realizations. The two estimates are close at the sampled sizes (see \cref{tab:sre-data}), as expected from the rephasing invariance of the disorder law. We compute \(\delta_M\) from pooled central-window moments of \(I_2\), retaining the eigenstate-to-eigenstate contribution within each realization. It is not the relative variance of the realization means. The errors are obtained by deleting whole realizations in the jackknife.

At \(\alpha=0.60\), the effective SRE slope is \(1.97\), close to the Haar asymptote of \(2\). The offset from that asymptote in \cref{fig:sre-data}(b) can be resolved using \cref{eq:sre-ann-scaling,tab:sre-data}. At \(M=512\), the direct annealed SRE is about \(0.131\) below \(2\ln M-\ln24\). The change in the IPR prefactor contributes \(-2\ln(c_M/2)\simeq-0.140\), whereas \(-\ln(1+\delta_M-\tfrac56\eta_M)\simeq+0.009\) gives a smaller, opposing correction. Thus the observed Haar offset at this size comes mainly from the mean IPR prefactor. At \(\alpha=1\), the slope is \(1.601\pm0.008\), where the standard error is obtained by adding the two independent endpoint variances and dividing the resulting standard deviation by \(\ln8\). This error does not include finite-size drift of the slope. The SRE is nearly size independent at \(\alpha=2\), while it increases slowly at \(\alpha=1.4\).

In \cref{fig:sre-data}(c), after normalization at \(M=64\), the values of \(\delta_M\) at \(M=512\) lie approximately \(4\%\), \(16\%\), and \(16\%\) above the corresponding \(B_2/M\) guides for \(\alpha=0.60,0.75,0.90\), respectively. Both quantities decay more slowly as \(\alpha\) increases. The scaling boundary at \(\alpha=3/4\) is supported by \cref{eq:b2-regimes} and the deterministic curves in \cref{fig:sre-data}(a). The data for \(\delta_M\) in the unitary \(b=1\) ensemble cover four sizes. Resolving its asymptotic exponent and any logarithmic correction would require a larger range of sizes.

\section{Discussion}

The deterministic and quantum diagnostics respond on different scales near \(\alpha=1\). In our finite-size window the mean gap ratio remains close to the GUE value even as \(M\langle I_2\rangle\) increases and the deterministic return grows logarithmically. The phase-sensitive return--IPR identity connects the coherent dynamics to eigenstate statistics, while the slow-drive response also depends on matrix elements between different energies.

For the weakly interacting model, \cref{eq:orbital-wick-response,eq:orbital-wick-finite-time} distinguish the initial correlation growth, fixed by the transfer matrix element, from the finite-time response, which also depends on detuning. On the localized side, \cref{eq:orbital-tail-bound} shows how algebraic orbital tails suppress distant transfers without imposing a finite range. The scale \(\alpha=1\) describes the free localization problem. Whether suppressed transfers for \(\alpha>1\) give rise to a long-lived prethermal window remains a question for interacting many-body dynamics.

Here local \(U(1)\) rephasings act on matter and on background couplings. Confinement tests require dynamical link degrees of freedom and a physical Gauss-law sector~\cite{Borla2024}. The fixed-axis stabilizer purity instead changes with the orientation of the measurement axes relative to the state. A multipartite entanglement test based on collective QFI would require a specified many-body partition and a bounded local generator.

\section{Conclusion}

Projecting out the stationary mode turns repeated gauge-allowed intensity transitions into a convergent operator geometric series. The first return moment changes its finite-size scaling at \(\alpha=1\); the second resolves a further crossover at \(\alpha=3/4\) in the deterministic kernel. The coherent return complements both by detecting loop phases and yielding the mean IPR through a time average.

In the interacting extension a local density coupling gives an antisymmetrized two-orbital overlap. Its matrix elements determine the initial four-point Wick residual for an allowed double transition and inherit a distance-dependent bound from the free-orbital tails. For the exactly solvable four-mode pair transfer, the gauge-invariant convolution purity, the fixed-frame stabilizer purity and the imbalance QFI distinguish different features of the same state. The exact stabilizer-purity sum for a one-particle Gaussian state then relates this fixed-frame diagnostic to participation moments without requiring a many-body simulation.

\appendix

\section{Microscopic coherent resolvent}
\label{app:coherent}

The return construction has a coherent operator generalization.  Let \(\mathcal P\) project onto a chosen gauge-invariant current sector and \(\mathcal Q=I-\mathcal P\).  For \(G(z)=(z-H)^{-1}\), define
\begin{align}
 g_{\mathcal P}(z)&=\bigl[z-\mathcal P H\mathcal P\bigr]^{-1},\\
 \Sigma_{\mathcal P}(z)&=\mathcal P H\mathcal Q
 \bigl[z-\mathcal QH\mathcal Q\bigr]^{-1}
 \mathcal QH\mathcal P.
\end{align}
For a source vector \(v\) in the range of \(\mathcal P\), write \(u=G(z)v=u_{\mathcal P}+u_{\mathcal Q}\). The \(\mathcal Q\) block of \((z-H)u=v\) has zero source, so
\[
 u_{\mathcal Q}=(z-\mathcal QH\mathcal Q)^{-1}\mathcal QH\mathcal P\,u_{\mathcal P}.
\]
All block inverses act on their indicated sectors. Substituting into the \(\mathcal P\) equation \((z-\mathcal P H\mathcal P)u_{\mathcal P}-\mathcal P H\mathcal Q\,u_{\mathcal Q}=v\) gives \((g_{\mathcal P}^{-1}-\Sigma_{\mathcal P})u_{\mathcal P}=v\). This Feshbach elimination yields
\begin{equation}
 \mathcal P G(z)\mathcal P
 =\bigl[g_{\mathcal P}^{-1}(z)-\Sigma_{\mathcal P}(z)\bigr]^{-1}.
 \label{eq:feshbach}
\end{equation}
Whenever
\begin{equation}
 \rho\!\left[\Sigma_{\mathcal P}(z)g_{\mathcal P}(z)\right]<1,
\end{equation}
factor \(g_{\mathcal P}^{-1}-\Sigma_{\mathcal P}=(I-\Sigma_{\mathcal P}g_{\mathcal P})g_{\mathcal P}^{-1}\). Inverting reverses the order of the factors and expanding the first factor's inverse gives
\begin{equation}
 \mathcal P G(z)\mathcal P
 =g_{\mathcal P}(z)
 \sum_{N=0}^{\infty}
 \left[\Sigma_{\mathcal P}(z)g_{\mathcal P}(z)\right]^N.
 \label{eq:coherentseries}
\end{equation}
Each power represents one more excursion from \(\mathcal P\) into \(\mathcal Q\) and back.  A scalar expression \(A/(1-x)\) follows only when the return block acts as a scalar on a closed rank-one channel, or when the relevant matrices are simultaneously reducible to independent eigenchannels.  Otherwise the inverse in \cref{eq:feshbach} is essential.

Under the gauge transformation in \cref{eq:gauge}, the projected resolvent transforms covariantly.  Its trace, determinant, pole positions, and diagonal matrix elements in a gauge-covariant basis are gauge invariant.  Unlike the intensity kernel (P), \cref{eq:coherentseries} retains interference and Wilson-loop phases.  It is therefore the appropriate next step for distinguishing orthogonal, unitary and symplectic current ensembles.

\section{Numerical protocol}
\label{app:numerical}

For each off-diagonal pair \(i<j\), we generated
\begin{equation}
 v_{ij}=\sqrt{\frac{w(d_{ij})}{2}}\,(x_{ij}+\ii y_{ij}),
 \qquad x_{ij},y_{ij}\sim\mathcal N(0,1),
\end{equation}
set \(v_{ji}=v_{ij}^*\), and drew \(\epsilon_i\sim\mathcal N(0,1)\). The pseudorandom stream uses the Park--Miller recurrence with multiplier \(48271\), modulus \(2147483647\), and initial seed \(260831\), followed by a Box--Muller transform. Each realization takes a disjoint block of length \(2^{19}\) in the stream. Blocks are assigned in lexicographic order of \(\alpha=(0.60,0.75,0.90,1.00,1.40,2.00)\), ascending \(M\), then realization index. For each block, the first \(M\) Gaussian pairs are used for the diagonals (first normal only); subsequent pairs are used for the upper triangle in row order. The central \(M/2\) levels are sorted in increasing energy. Ratios use only spacings within that window. The means are formed with equal weight for every retained eigenstate and every realization. Linear statistics use standard errors across realization means; nonlinear functions of the pooled moments use a delete-one-realization jackknife.

For the deterministic panels, the discrete Fourier transform of the first row of \(P\) supplies all \(\lambda(q)\); the uniform mode is omitted before taking inverse moments. For the SRE panels no many-body diagonalization or Pauli-string enumeration is needed: each eigenvector is post-processed in \(O(M)\).

%\section*{Data availability}
%Appendix~\ref{app:numerical} specifies the random-number stream, sampling window and error estimates for \cref{tab:data,tab:sre-data,fig:results,fig:sre-data}. The triangle-flux and four-mode results are analytical.

\end{document}